\documentclass[aip,jcp,reprint,amsmath,amssymb]{revtex4-1}
\usepackage{graphicx}
\usepackage{bm}
\usepackage{xcolor}
\usepackage{dcolumn}
\usepackage[normalem]{ulem}

\newcommand{\figfile}[2]{\IfFileExists{#1}%
  {\includegraphics[width=#2]{#1}}%
  {\fbox{\parbox[c][3.2cm][c]{\dimexpr0.9\dimexpr#2\relax\relax}{\centering\small\color{gray}missing figure:\\ \expandafter\detokenize\expandafter{#1}}}}}

\newcommand{\ta}{\tau_\alpha}
\newcommand{\CR}{C_R}
\newcommand{\Lmax}{L_{\max}}

\begin{document}

\title{Angular information in the caging potential closes the structure dynamics gap between two dimensional glass formers with and without medium range crystalline order}

\author{Mohit Sharma}
\affiliation{Polymer Science and Engineering Division, CSIR-National Chemical Laboratory, Pune 411008, India}
\affiliation{Academy of Scientific and Innovative Research (AcSIR), Ghaziabad 201002, India}
\author{Sarika Maitra Bhattacharyya}
\email{mb.sarika@ncl.res.in}
\affiliation{Polymer Science and Engineering Division, CSIR-National Chemical Laboratory, Pune 411008, India}
\affiliation{Academy of Scientific and Innovative Research (AcSIR), Ghaziabad 201002, India}

\begin{abstract}
We study how well local structure predicts mobility in four two dimensional Kob Andersen type mixtures with Lennard Jones or purely repulsive Weeks Chandler Andersen interactions, at compositions 50:50 and 65:35. The 50:50 mixtures develop medium range crystalline order (MRCO), whereas the 65:35 mixtures are disordered. We compare the correlation of several structural order parameters with the dynamics and find that the caging potential is the most consistent predictor across the systems. For the isotropic caging potential, the correlation is higher in the systems with MRCO than in the disordered ones. Coarse graining strongly increases the correlation, with a maximum at a length common to all order parameters of a system. The anisotropic caging potential, computed from the angle resolved pair distribution function, correlates with the mobility at later times than the isotropic one, and in 65:35 systems its correlation grows substantially at long times. Comparing the correlations at their respective maxima, which occur at different times, the anisotropic caging potential is similarly predictive in systems with and without MRCO, so the large difference seen for the isotropic form disappears. Increasing the range of particles contributing to the anisotropic caging potential raises the correlation, shifts its maximum to longer times and weakens its dependence on the coarse graining length. Thus angular ordering in the structure carries information from beyond the nearest neighbours that is relevant to the long time dynamics, and makes the anisotropic caging potential as good a predictor without MRCO as with it.

\end{abstract}

\maketitle

\section{INTRODUCTION}

The dramatic slowing down of a liquid approaching the glass transition is not accompanied by any obvious change in its static structure, and its origin remains one of the central open problems in condensed matter physics\cite{ediger2000,debenedetti2001,dyre2006,lubchenko2007,bertheir_baroli_review}. Another hallmark of the supercooled regime is dynamic heterogeneity, in which some particles move far more than others\cite{kob1997,donati1999,lacevic2003}. A central question is how much of this heterogeneity is encoded in the static structural properties\cite{widmer2006,widmer2008,royall2015,widmer2006fv,smessaert2014,jack2014,dunleavy2015,cubuk2015,schoenholz2016,richard2020,landes2020,ganapathi2021}.

In the frustration based approaches, the local structure favoured by a liquid cannot tile space, so the growth of order is frustrated and the liquid breaks up into domains whose length scale grows on cooling\cite{tarjus2005,tarjus2010}. In some liquids this growing structure is visible as medium range crystalline order (MRCO), which is found in particular in two dimensional mixtures\cite{kawasaki2007,shintani2006,tanaka2010,kawasaki2011_frustation,tah2018}. Whether MRCO controls the slowing down\cite{tanaka2010,kawasaki2007,russo2015,leocmach2013,tah2018}, or is one manifestation of frustration limited domains\cite{sausset2008a}, is still debated. It is shown that systems which are less frustrated towards crystallisation and have MRCO, the static and the dynamic length scales grow together; otherwise, the static length scale grows slower than the dynamic length scale\cite{sausset2008a,tah2018}. It has been suggested that structure plays a stronger role in the dynamics of systems with MRCO than in those without\cite{tah2018}. Tong and Tanaka found a good structure dynamics correlation using a hexatic bond orientational order parameter in a two dimensional polydisperse system, and a local packing based order parameter in a two dimensional binary system. They also showed that the static length scales of systems with and without MRCO grow like their respective dynamic length scales\cite{tong2018}.

The correlation between structure and dynamics has been studied for many systems using different order parameters. Early studies of local composition, free volume, potential energy, density and locally favoured structures gave a mixed picture, with correlations that depend strongly on the system and the order parameter\cite{widmer2005,hocky2014,jack2014}. Berthier and Jack argued that the link is weak for single particles but exists at larger length scales\cite{berthier2007}, and averaging an order parameter over the neighbourhood of a particle has since been used\cite{tong2018,tong2019,tong2020,hocky2014,jack2014}. Some of us developed the mean field caging potential as an order parameter\cite{nandi2017,nandi2021,sharma2022}. It was derived using the density functional theory\cite{schweizer2005} with the Ramakrishnan Yussouff free energy functional\cite{ry1979}, and was computed at the particle level from the pair structure\cite{sharma2022,sharma2023, patel2023,sahu2024,sanket2025,sharma2025}. It was shown that the order parameter not only predicts the dynamics in three dimensional Kob Andersen mixtures\cite{sharma2023,sharma2025} but can also be applied even in colloidal experiments to describe local order and its correlation with the dynamics\cite{sahu2024}. Like earlier studies it was found that the correlation improves after averaging over neighbours\cite{sharma2023,kumawat2026}. The two body excess entropy is another quantity with a microscopic basis\cite{rosenfeld1977,dzugutov1996,charusita2008}, and it was shown to be a good predictor of the dynamics\cite{sharma2023,wu2026}.

Machine learning (ML) studies have pushed the accuracy of such predictions much further. Supervised approaches, like the softness of Liu and coworkers\cite{cubuk2017,schoenholz2016}, the graph neural networks\cite{bapst2020} and physics inspired ML studies\cite{jung2023}, reach high accuracy, and unsupervised approaches can identify structurally distinct environments without any knowledge of the dynamics\cite{boattini2020,coslovich2020,coslovich2022}. Most recently, autoencoders trained on local structural descriptors have been shown to resolve crystal like order and to correlate with the dynamics in Kob Andersen mixtures across compositions\cite{kumawat2026}. In spite of this success, physically motivated and interpretable order parameters remain valuable, because they tell us which kind of information controls the dynamics, and in which systems.

In two dimensions, strong correlations between structure and dynamics have been reported in ML studies\cite{cubuk2017,oyama2023,sharma2024ozawa,sharma2026ozawa}, using the order parameters proposed by Tong and Tanaka\cite{tong2018,tong2019} and also recently with entropy based descriptors\cite{wu2026}. Moreover, systems with MRCO are much easier to find in two dimensions than in three, so mixtures with and without MRCO can be compared under otherwise similar conditions. The microscopic caging potential has so far been developed and tested mostly in three dimensions, and its role in systems with and without MRCO has not been tested. It is important to test the predictability of this order parameter in two dimensions, which is the aim of the present work.

A second question concerns the kind of structural information that is needed. Although the structure of a liquid is nearly isotropic at low density or high temperature, the angular order strengthens and extends to larger distances on cooling or compression\cite{sarika_PRL2002, steinhardt_boo_glass,zhang2020,singh2023}, and recent studies indicate that this anisotropy matters for the dynamics\cite{zhang2020,singh2023, mishra2026,xia2023}. As discussed above, Tanaka and coworkers have shown that angular, local packing based order parameters control the dynamics\cite{tong2018,tong2019,tong2020}. Work by Kob and coworkers showed that four point angular correlation functions reveal order extending over several particle diameters\cite{zhang2020}, which in colloidal liquids correlates with dynamic heterogeneity\cite{singh2023}. The anisotropy of the cage has been linked to higher mobility\cite{zhang2024cage}, and an anisotropic medium range order has been connected to dynamic crossovers\cite{mishra2026}. For colloidal liquids, order parameters like two body excess entropy, built from the angle resolved pair distribution function, correlate with the dynamics better than its conventional radial counterpart\cite{xia2023}. All order parameters based on the radial distribution function, including the caging potential in its original form, discard this information, since they depend only on the distances to the neighbours and not on their angular arrangement.

In this paper we study the structure dynamics correlation in four two  dimensional Kob Andersen type binary mixtures with Lennard Jones (LJ) and Weeks Chandler Andersen (WCA) interactions at two compositions, 50:50 and 65:35. The 50:50 mixtures develop MRCO with square lattice structure, whereas the 65:35 mixtures are disordered. We study several structural order parameters: the caging potential, the two body excess entropy, the local energy, the Voronoi free volume and the fourfold bond orientational order. For the caging potential and the two body excess entropy we study both an isotropic and an anisotropic form. Our results can be summarised as follows. First, for the isotropic order parameters, the systems with MRCO show the strongest structure dynamics correlation, and among the four systems it is highest for the 50:50 LJ mixture and lowest for the 65:35 WCA mixture. This is consistent with suggestions of MRCO strengthening the coupling between structure and dynamics\cite{tah2018,sausset2008a}, and, as observed before\cite{sharma2023}, attractive interactions strengthen it further. Second, among the different order parameters the caging potential is the most consistent predictor of the dynamics in all the systems. Most importantly, we show that the anisotropic order parameters carry information on structural order beyond the neighbourhood of the central particle, and that this information correlates with the longer time dynamics. In particular, the anisotropic caging potential reaches its maximum correlation at a later time than the isotropic one. When the two kinds of system are compared at their respective maxima, rather than at the same time $\tau_\alpha$, the anisotropic caging potential is similarly predictive in the systems with and without MRCO, so the large difference seen for the isotropic caging potential disappears. Thus, once anisotropic information is included, the caging potential is as good a predictor of the dynamics in a system without MRCO as in one with MRCO. For the 80:20 LJ system, which is a well known MRCO forming system, we show in Appendix~\ref{app:LJ8020} that, apart from the hexatic order parameter $|\psi_6|$ and the isotropic two body excess entropy, all other order parameters fail to describe the dynamics.

The paper is organised as follows. Section~\ref{sec:sim} gives the simulation details and Sec.~\ref{sec:meth} the methodology. Section~\ref{sec:res} presents the results, and Sec.~\ref{sec:concl} concludes. The appendices analyse the other anisotropic order parameters, compare coarse graining with increasing the integration range, and examine an 80:20 LJ system with hexatic order.
\section{Simulation details}
\label{sec:sim}
We study four two dimensional binary mixtures of Kob Andersen type\cite{kobandersen1994}, interacting either through the Lennard Jones (LJ) potential or through its purely repulsive counterpart, the Weeks Chandler Andersen (WCA) potential\cite{wca1971}, at two compositions, $x_A=0.50,\,x_B=0.50$ and $x_A=0.65,\,x_B=0.35$.
The systems are denoted 50:50 LJ, 50:50 WCA, 65:35 LJ and 65:35 WCA.
The interaction between particles of types $u,v\in\{A,B\}$ is
\begin{equation}
U_{uv}(r)=
\begin{cases}
U^{\mathrm{LJ}}_{uv}(r)-U^{\mathrm{LJ}}_{uv}\!\left(r^c_{uv}\right), & r\le r^c_{uv},\\[2pt]
0, & r>r^c_{uv},
\end{cases}
\label{eq:U}
\end{equation}
where
\begin{equation}
U^{\mathrm{LJ}}_{uv}(r)=4\epsilon_{uv}\left[\left(\frac{\sigma_{uv}}{r}\right)^{12}-\left(\frac{\sigma_{uv}}{r}\right)^{6}\right].
\label{eq:LJ}
\end{equation}
The cutoff is $r^c_{uv}=2.5\,\sigma_{uv}$ for the LJ system.
For the WCA system it is the position of the minimum of $U^{\mathrm{LJ}}_{uv}$, $r^c_{uv}=2^{1/6}\sigma_{uv}$.
The parameters are $\sigma_{AA}=1.0$, $\sigma_{AB}=0.8$, $\sigma_{BB}=0.88$, $\epsilon_{AA}=1.0$, $\epsilon_{AB}=1.5$, $\epsilon_{BB}=0.5$ and $m_A=m_B=1$.
Lengths, temperatures and times are expressed in units of $\sigma_{AA}$, $\epsilon_{AA}/k_B$ and $(m\sigma_{AA}^2/\epsilon_{AA})^{1/2}$, respectively, and $k_B=1$.

All systems contain $N=5000$ particles in a square box of side $L_{\mathrm{box}}\approx 64.55\,\sigma_{AA}$ with periodic boundary conditions, corresponding to a fixed number density $\rho=N/L_{\mathrm{box}}^{2}=1.2$. Molecular dynamics simulations were performed with the LAMMPS package\cite{plimpton1995} in the canonical ensemble using a Nos\'e--Hoover thermostat.

To compare the four systems at the same degree of supercooling, the temperature of each system was chosen such that its $\alpha$ relaxation time, defined in Sec.~\ref{sec:tau}, is $\ta\approx10^3$ (Table~\ref{tab:T}).

\section{Methodology}
\label{sec:meth}
\subsection{Cage relative mobility and isoconfigurational ensemble}
\label{sec:mob}
In two dimensions, long wavelength fluctuations contribute strongly to the displacements of the particles and mask the local rearrangements of interest\cite{flenner2015,vivek2017,illing2017,shiba2016}.
We therefore use cage relative displacements,
\begin{align}
\Delta\mathbf r_i(t) &= \mathbf r_i(t)-\mathbf r_i(0),
\label{eq:dr}\\
\Delta\mathbf r^{\mathrm{CR}}_i(t) &= \Delta\mathbf r_i(t)-\frac{1}{N^{\mathrm{nb}}_i}\sum_{j\in \mathrm{nb}(i)}\Delta\mathbf r_j(t),
\label{eq:CR}
\end{align}
where $\mathrm{nb}(i)$ is the set of $N^{\mathrm{nb}}_i$ neighbours of particle $i$ within a distance $r_{\mathrm{nb}}=1.6$ for the 50:50 compositions and $1.4$ for the 65:35 compositions, determined at $t=0$.
We analyse 36 independent configurations of each system.
To remove the dependence on the initial momenta, we use the isoconfigurational ensemble\cite{widmer2005,widmer2008}: from each configuration, $N_{\mathrm{IC}}=100$ trajectories are started, each with a different set of initial velocities drawn randomly from the Maxwell-Boltzmann distribution at the temperature of the system.
The mobility of particle $i$ is
\begin{equation}
\mu_i(t)=\frac{1}{N_{\mathrm{IC}}}\sum_{k=1}^{N_{\mathrm{IC}}}\left|\Delta\mathbf r^{\mathrm{CR}}_{i,k}(t)\right|,
\label{eq:mu}
\end{equation}
where $k$ labels the trajectory.
The mobility and all correlations below are calculated over $A$ particles.

\subsection{Relaxation time}
\label{sec:tau}
The $\alpha$ relaxation time $\ta$ is defined through the overlap function\cite{sengupta2011,sharma2025}
\begin{equation}
q(t)=\frac1N\sum_{i=1}^{N}\omega\!\left(\left|\Delta\mathbf r^{\mathrm{CR}}_i(t)\right|\right),
\label{eq:q}
\end{equation}
where $\Delta\mathbf r^{\mathrm{CR}}_i(t)$ is the cage relative displacement of Eq.~(\ref{eq:CR}), $\omega(x)=1$ for $x\le a$ and $0$ otherwise, with $a=0.3$, and $\ta$ is the time at which $q(\ta)=1/e$.
The cutoff $a=0.3$ is chosen to be comparable to the root-mean-squared displacement in the plateau regime between the ballistic and the diffusive regimes, so that the small vibrational displacements inside a cage are not counted as relaxation.

The temperature dependence of $\ta$ is shown in Sec.~\ref{sec:res}. We use $\ta$ to set the state points ($\ta\approx10^3$, Table ~\ref{tab:T}), as the unit of time $t/\ta$, and as the time at which the mobility is evaluated when the correlation is studied as a function of the coarse graining length $L$.

\begin{table}[b]
\caption{Composition, temperature and $\alpha$ relaxation time of the four systems studied at $\rho=1.2$. The temperatures were chosen such that $\ta\approx10^3$ in all cases.}
\label{tab:T}
\begin{ruledtabular}
\begin{tabular}{lcccc}
System & $x_A$ & $x_B$ & $T$ & $\ta$\\
\hline
50:50 LJ & 0.50 & 0.50 & 0.53 & 1026\\
50:50 WCA & 0.50 & 0.50 & 0.20 & 1101\\
65:35 LJ & 0.65 & 0.35 & 0.48 & 1264\\
65:35 WCA & 0.65 & 0.35 & 0.36 & 999\\
\end{tabular}
\end{ruledtabular}
\end{table}

\subsection{Order parameters}
\label{sec:cage}
All order parameters are calculated for each particle $i$, of type $u$, from its local environment.

\emph{Isotropic caging potential.}
The depth of the mean field caging potential, obtained from dynamic density functional theory with the Ramakrishnan Yussouff free energy\cite{ry1979,nandi2017,nandi2021}, measures the stiffness of the cage of a particle\cite{sharma2022,sharma2023}:
\begin{equation}
\beta\phi^{i} =-\rho\sum_v x_v\int_{r_{low}}^{r_{\max}}2\pi r\,C^i_{uv}(r)\,g^i_{uv}(r)\,dr .
\label{eq:cage}
\end{equation}
Here $\beta = 1/(k_{B}T)$, $x_v$ is the fraction of particles of type $v$, $g^i_{uv}(r)$ is the radial distribution function of the type-$v$ neighbours of particle $i$ (Sec.~\ref{sec:aniso}), and $C^i_{uv}(r)$ is the direct correlation function, obtained from the hypernetted-chain (HNC) closure\cite{morita1958,vanleeuwen1959,hansen},
\begin{equation}
C^i_{uv}(r)=-\beta U_{uv}(r)+\left[g^i_{uv}(r)-1\right]-\ln g^i_{uv}(r),
\label{eq:HNC}
\end{equation}
with the pair potential $U_{uv}$ of Eq.~(\ref{eq:U}). We use the depth $|\beta\phi^{i}|$ as the order parameter. In the modified form\cite{sharma2023,patel2023, sharma2025} $\beta\phi^{i,M}$, which we call the modified isotropic caging potential, the direct correlation function $C^i_{uv}(r)$ is replaced by the total correlation function $h^i_{uv}(r)=g^i_{uv}(r)-1$, which is related to $C^i_{uv}(r)$ through the Ornstein-Zernike relation\cite{hansen} and carries the long range correlations. This form does not require $U_{uv}$, and was introduced for experimental systems where $U_{uv}$ is unknown\cite{sahu2024} and for repulsive three dimensional systems, where the divergence of $\beta U_{uv}(r)$ at small $r$ makes $C^i_{uv}(r)$ unreliable\cite{sharma2023,patel2023, sharma2025}. Here, it is used only for comparison. The caging potential and its modified form were used in our earlier work\cite{sharma2022,sharma2023} in forms that depend only on the radial distribution function of the neighbours. We call these the isotropic forms. Their anisotropic counterparts, which use the angle resolved distribution function $g^i_{uv}(r,\theta)$ (Sec.~\ref{sec:aniso}), are introduced below.

\emph{Anisotropic caging potential.}
To keep the angular arrangement of the neighbours, $g^i_{uv}(r)$ is replaced by the angle resolved pair distribution function $g^i_{uv}(r,\theta)$ (Sec.~\ref{sec:aniso}), and $C^i_{uv}(r,\theta)$ is given by Eq.~(\ref{eq:HNC}) with $g^i_{uv}(r,\theta)$ in place of $g^i_{uv}(r)$,
\begin{equation}
\beta\phi^{i}_{\theta}=-\rho\sum_v x_v\int_{r_{low}}^{r_{\max}}\!\!\int_0^{2\pi}r\,C^i_{uv}(r,\theta)\,g^i_{uv}(r,\theta)\,dr\,d\theta .
\label{eq:cagetheta}
\end{equation}
The modified form $\beta\phi^{i,M}_{\theta}$ uses $h^i_{uv}(r,\theta)=g^i_{uv}(r,\theta)-1$ in place of $C^i_{uv}(r,\theta)$. Because the integrand is nonlinear in $g$, $\beta\phi_{\theta}$ is sensitive to the angular fluctuations of the neighbours, whereas $\beta\phi$ contains only their angular average.

\emph{Two body excess entropy.}
The pair contribution to the excess entropy\cite{charusita2008,banerjee2014,nandi2015,banerjee2016} is evaluated at the particle level from the same distribution functions. In the isotropic form,
\begin{align}
S_2^{i}=-\frac{\rho}{2}\sum_v x_v\int_{r_{low}}^{r_{\max}}\Big[&g^i_{uv}(r)\ln g^i_{uv}(r)\nonumber\\
&-g^i_{uv}(r)+1\Big]2\pi r\,dr ,
\label{eq:S2}
\end{align}
and in the anisotropic form,
\begin{align}
S^{i}_{2,\theta}=-\frac{\rho}{2}\sum_v x_v\int_{r_{low}}^{r_{\max}}\!\!\int_0^{2\pi}\Big[&g^i_{uv}(r,\theta)\ln g^i_{uv}(r,\theta)\nonumber\\
&-g^i_{uv}(r,\theta)+1\Big]r\,dr\,d\theta ,
\label{eq:S2theta}
\end{align}
with $k_B=1$. Here $S_2\le0$, and $|S_2|$ is larger for a more structured environment.

\emph{Bond orientational order, $|\psi_4|$ and $|\psi_6|$.}
Fourfold (square-like) and sixfold (hexagonal) bond orientational order are quantified by\cite{nelson1979_hexatic}
\begin{equation}
|\psi_{n}^{i}|=\left|\frac1{n_i}\sum_{j=1}^{n_i}e^{n\mathrm{i}\theta_{ij}}\right| ,\quad n=4,6,
\label{eq:psin}
\end{equation}
where the sum runs over the $n_i$ neighbours $j$ of particle $i$ within a cutoff $r_n$, and $\theta_{ij}$ is the angle of the bond $ij$ with respect to a fixed axis.
For $|\psi_4|$ only neighbours of the \emph{same} type ($A$-$A$ or $B$-$B$) are counted, with $r_4=1.62\,\sigma_{AA}$ for both types in the 50:50 systems, and $r_4=1.40$ ($A$) and $1.60$ ($B$) in the 65:35 systems. $|\psi_6|$ is used only for the 80:20 LJ system studied in Appendix~\ref{app:LJ8020}, with $r_6=1.40\,\sigma_{AA}$. $|\psi_n|=1$ for a perfect $n$-fold arrangement of the neighbours and is small in its absence.

\emph{Local energy, $e_{\mathrm{loc}}$.}
The local energy of particle $i$ is calculated directly from the particle positions,
\begin{equation}
e^{i}_{\mathrm{loc}}=\frac12\sum_{j\neq i,\;r_{ij}\le r^c_{uv}}U_{uv}(r_{ij}) ,
\label{eq:eloc}
\end{equation}
where $u$ and $v$ are the types of particles $i$ and $j$, and $r^c_{uv}$ is the cutoff of Eq.~(\ref{eq:U}).

\emph{Voronoi free volume, $v_{\mathrm{free}}$.}
The Voronoi free volume of particle $i$, of type $u$, is
\begin{equation}
v_{\mathrm{free}}^i=A_{\mathrm{vor}}(i)-\pi\left(\frac{\sigma_{uu}}{2}\right)^2 ,
\label{eq:vfree}
\end{equation}
where $A_{\mathrm{vor}}(i)$ is the area of its Voronoi cell and $\sigma_{uu}$ its diameter ($\sigma_{AA}=1$, $\sigma_{BB}=0.88$). The cell is built under periodic boundary conditions using the radical (power) tessellation\cite{gellatly1982}, in which the dividing line between $i$ and a neighbour $j$, of type $v$, lies at a distance $(r_{ij}^2+\sigma_{uu}^2/4-\sigma_{vv}^2/4)/(2r_{ij})$ from $i$, so that the different sizes of $A$ and $B$ particles are accounted for.

\subsection{Radial and angle resolved distribution functions}
\label{sec:aniso}
The distribution of the type-$v$ neighbours around particle $i$ (of type $u$) in polar coordinates is
\begin{equation}
g^i_{uv}(r,\theta)=\frac{1}{\rho_v\,r}\sum_{j\in v}\delta(r-r_{ij})\,\delta(\theta-\theta_{ij}),
\label{eq:grthetadelta}
\end{equation}
where $\rho_v=x_v\rho$ and $\theta_{ij}$ is the polar angle of the bond $ij$.
Since this is a sum of delta functions, we use the Gaussian approximation\cite{piaggi2017,sharma2022}, replacing each delta function by a normalised Gaussian,
\begin{align}
g^i_{uv}(r,\theta)=\frac{1}{\rho_v\,r}\sum_{j\in v}\frac{1}{2\pi\,\delta_r\,\delta_{\theta,ij}}\exp\!\Big[&-\frac{(r-r_{ij})^2}{2\delta_r^2}\nonumber\\
&-\frac{(\theta-\theta_{ij})^2}{2\delta_{\theta,ij}^2}\Big],
\label{eq:grthetaG}
\end{align}
with radial width $\delta_r = 0.09\,\sigma_{AA}$ and angular width $\delta_{\theta,ij} = \delta_s/\bar r_{ij}$, where $\bar r_{ij} = (r + r_{ij})/2$, i.e.\ a fixed arc length $\delta_s = 0.30\,\sigma_{AA}$. The function is evaluated on a grid with spacing of $0.01\,\sigma_{AA}$ in r and $2\pi/360$ in $\theta$.

The radial distribution function of particle $i$ is the angular average
\begin{equation}
g^i_{uv}(r)=\frac1{2\pi}\int_0^{2\pi}g^i_{uv}(r,\theta)\,d\theta .
\label{eq:gr}
\end{equation}
Averaging $g^i_{uv}(r)$ over all particles $i$ of type $u$ (and over configurations) gives the partial radial distribution function, $g_{uv}(r)=N_u^{-1}\sum_{i\in u}g^i_{uv}(r)$, which describes the average pair structure between particles of types $u$ and $v$. The partial functions are combined into the total radial distribution function (rdf), $g(r)=\sum_{u,v}x_ux_v\,g_{uv}(r)$, whose minima define the cutoff $r_{\max}$ below.

Similarly, the angular distribution of the neighbours of particle $i$ is obtained by integrating $g^i_{uv}(r,\theta)$ over $r$ instead of $\theta$,
\begin{equation}
g^i(\theta)=\sum_v x_v\,\frac{2}{r_{\max}^2}\int_0^{r_{\max}}g^i_{uv}(r,\theta)\,r\,dr .
\label{eq:gth}
\end{equation}
Since the radial Gaussian is normalised, it drops out on integration over $r$; in practice $g^i(\theta)$ is therefore obtained directly from the neighbours with $r_{ij}\le r_{\max}$, with angular width $\delta_s/r_{ij}$. The integrals of Sec.~\ref{sec:cage} run from $r_{low}$, the distance below which $g_{uv}(r)$ vanishes, to $r_{\max}$, which is set at the $l$-th minimum $m_l$ of the total $g(r)$ (Fig.~\ref{fig:gtotal}) and therefore encloses the first $l$ coordination shells. In the caging potential, terms with $g^i_{uv}<10^{-5}$ are discarded
because of the logarithm in Eq.~(\ref{eq:HNC}).

\subsection{Spearman rank correlation and sign convention}
\label{sec:spear}
The correlation between an order parameter $X$ of the initial configuration and the mobility $\mu$ is quantified by the Spearman rank correlation\cite{spearman1904},
\begin{equation}
\CR(X,\mu)=1-\frac{6\sum_{i=1}^{N_A}d_i^2}{N_A\,(N_A^2-1)},\qquad d_i=R(X_i)-R(\mu_i),
\label{eq:spearman}
\end{equation}
where $R(\cdot)$ denotes the rank, tied values are given the average rank, and $N_A$ is the number of A particles over which the correlation is computed. $\CR$ is computed separately for each of the 36 configurations and then averaged.

\emph{Sign convention.}
Physical arguments fix the sign of $\CR$ expected for each order parameter.
A deeper cage (caging potentials) and a higher $|\psi_4|$ should lead to lower mobility, so $\CR<0$; a larger $S_2$, $e_{\mathrm{loc}}$, $v_{\mathrm{free}}$ or $CV_{g\theta}$ (the coefficient of variation of $g^i(\theta)$, defined in Eq.~(\ref{eq:CV}) of Sec.~\ref{sec:res}) should lead to higher mobility,
so $\CR>0$. We plot $|\CR|$ to compare the order parameters on one scale; closed symbols mark the physically correct correlation and open symbols mark points where $\CR$ is correlated but in an  unphysical manner such as deeper caging potential showing higher mobility (see Appendix~\ref{app:LJ8020} for a system where it is not).

\section{Results and discussion}
\label{sec:res}
\begin{figure}[t]
\centering
\includegraphics[width=0.45\textwidth]{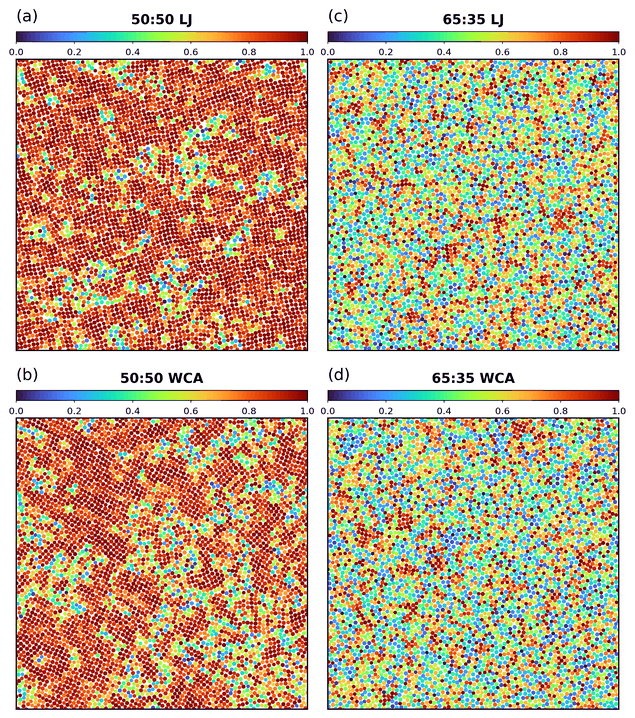}
\caption{Particle configurations of (a) 50:50 LJ, (b) 50:50 WCA, (c) 65:35 LJ and (d) 65:35 WCA. Particles are coloured by the  $|\psi_4|$ value (Eq.~(\ref{eq:psin})), computed from same type neighbours (same colour scale in all panels).}
\label{fig:snap}
\end{figure}

\begin{figure}[t]
\centering
\includegraphics[width=\columnwidth]{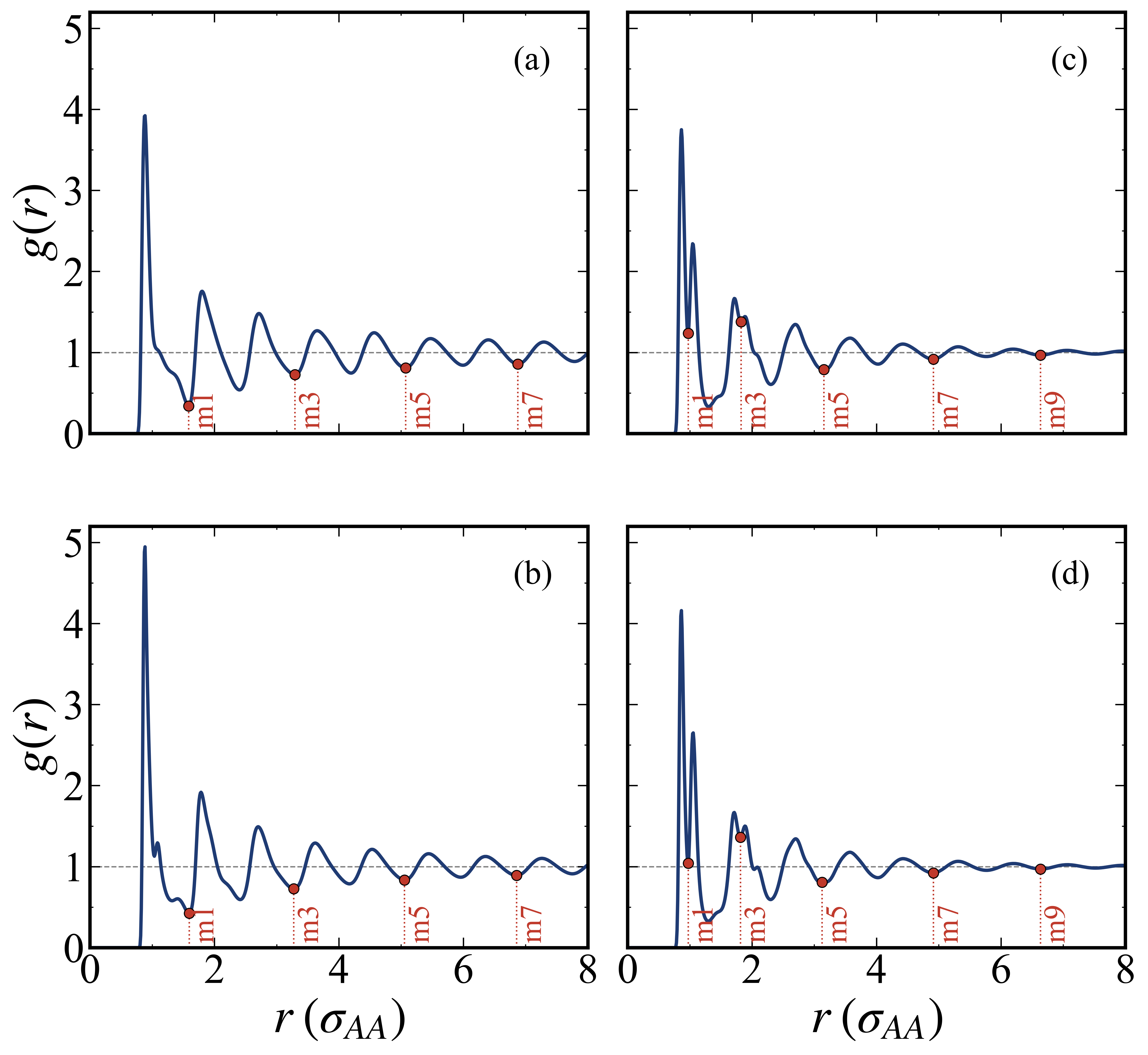}
\caption{Total radial distribution function $g(r)$ for (a) 50:50 LJ, (b) 50:50 WCA, (c) 65:35 LJ and (d) 65:35 WCA; temperatures are listed in Table~\ref{tab:T}. The red circles mark every second minimum of $g(r)$, labelled $m_l$ with $l=1,3,5,\dots$ counting from the first minimum after the main peak. The dashed horizontal line marks $g(r)=1$.}
\label{fig:gtotal}
\end{figure}

\begin{figure}[t]
\centering
\includegraphics[width=\columnwidth]{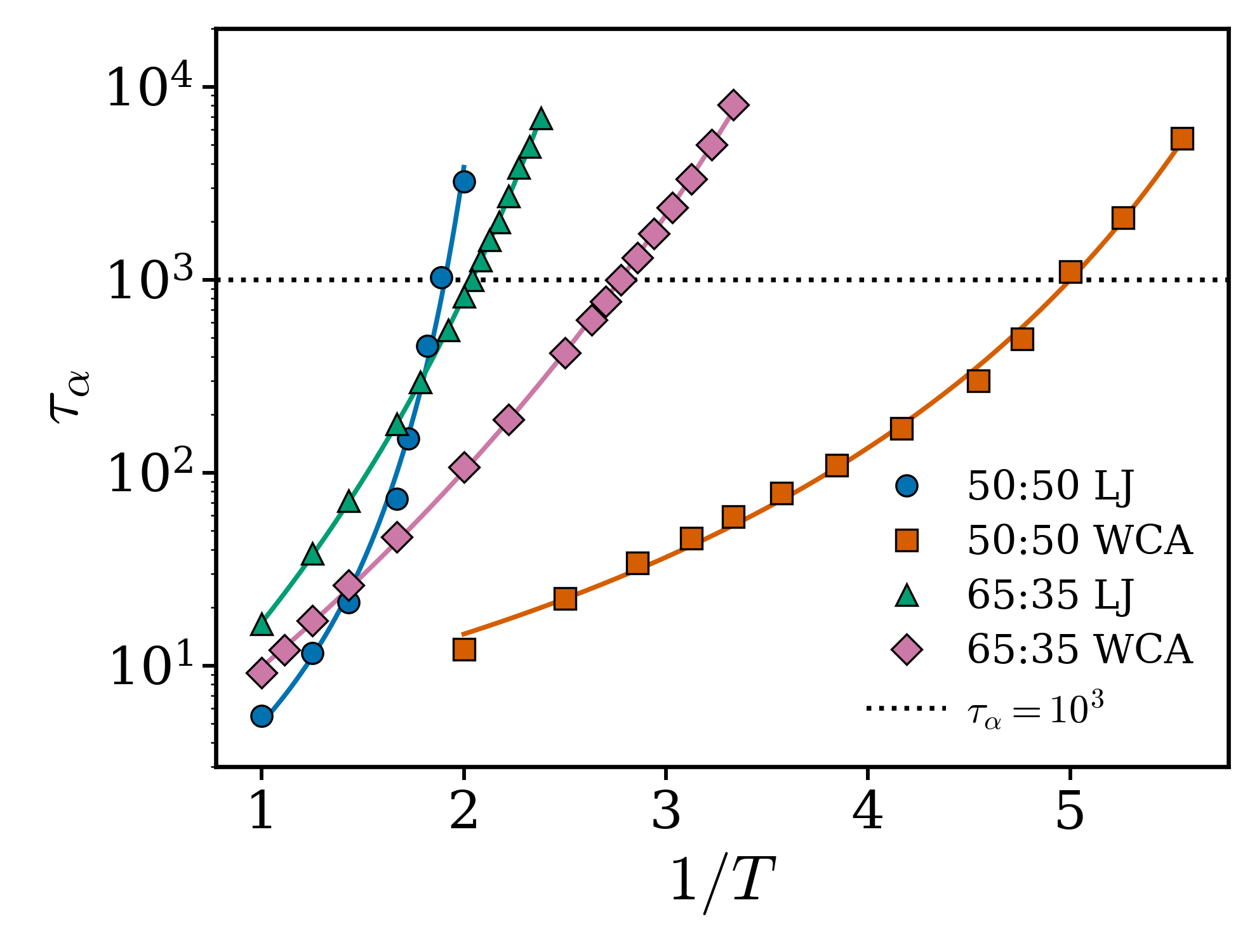}
\caption{Relaxation time $\ta$ against $1/T$ for the 50:50 LJ, 50:50 WCA, 65:35 LJ and 65:35 WCA systems at $\rho=1.2$. Symbols are simulation data and solid lines are Vogel Fulcher Tammann (VFT) fits (Eq.~(\ref{eq:VFT})) with the parameters given in Table~\ref{tab:VFT}. The dotted horizontal line marks $\ta=10^3$, the relaxation time at which the state points of this work were chosen (Table~\ref{tab:T}).}
\label{fig:vft}
\end{figure}

In this work, we primarily study four two dimensional systems: the Kob Andersen binary mixture at two compositions, 50:50 and 65:35, and, for each composition, we study systems where particles interact via the attractive LJ potential and its repulsive counterpart, the WCA potential. We find that the 50:50 LJ and 50:50 WCA systems have MRCO and, as found in earlier studies, the 65:35 systems  both for LJ and WCA interactions do not have any MRCO\cite{wu2026,kob_lj6535}. The crystal structure that is formed in the 50:50 mixture is the square lattice which can be identified by the fourfold bond orientational order, $|\psi_4|$ (Eq.~(\ref{eq:psin})). In Fig.~\ref{fig:snap} we plot the $|\psi_4|$ for a single snapshot of all four systems. We see MRCO like structures in the 50:50 systems. In the 65:35 systems, although few particles have a square lattice structure, the order is local. In Fig.~\ref{fig:gtotal} we plot the radial distribution functions for all the systems. As expected, the rdfs of the systems with MRCO show long range positional order. 

We also plot the relaxation time of the systems obtained from the cage relative overlap function (see Sec. ~\ref{sec:tau}). 
It shows that although there is long range structural order, the dynamics relaxes and the relaxation time is finite. Fig.~\ref{fig:vft} shows the $\alpha$ relaxation time $\ta$ of the four systems as a function of $1/T$. $\ta$ is defined as in Sec.~\ref{sec:tau}, as the time at which the overlap function decays to $q(\ta)=0.367\approx1/e$. The lines are fits to the Vogel-Fulcher-Tammann (VFT) form\cite{garciacolin1989}
\begin{equation}
\ta=\tau_0\exp\!\left[\frac{T_{\mathrm{VFT}}}{K_{\mathrm{VFT}}\,(T-T_{\mathrm{VFT}})}\right],
\label{eq:VFT}
\end{equation}
where $\tau_0$ is a prefactor, $T_{\mathrm{VFT}}$ is the temperature at which the extrapolated $\ta$ diverges and $K_{\mathrm{VFT}}$ is the kinetic fragility parameter. A higher value of $K_{\mathrm{VFT}}$ implies faster growth of the relaxation times. The  $T_{\mathrm{VFT}}$ and $K_{\mathrm{VFT}}$ values for the four systems are listed in Table~\ref{tab:VFT}.  
\begin{table}[t]
\caption{Parameters of the VFT fit (Eq.~(\ref{eq:VFT})), together
with the temperature range used in the fit. $\tau_0$ is the prefactor, $T_{\mathrm{VFT}}$ the temperature at which the extrapolated $\tau_\alpha$ diverges, and $K_{\mathrm{VFT}}$ the kinetic fragility parameter. The errors are the standard errors of the fit.}
\label{tab:VFT}
\begin{ruledtabular}
\setlength{\tabcolsep}{3pt}
\begin{tabular}{lcccc}
System & $T$ range & $\tau_0$ & $T_{\mathrm{VFT}}$ & $K_{\mathrm{VFT}}$\\
\hline
50:50 LJ & $0.50$--$1.00$ & 0.93 & 0.372\,$\pm$\,0.020 & 0.351\,$\pm$\,0.086\\
50:50 WCA & $0.18$--$0.50$ & 4.38 & 0.115\,$\pm$\,0.005 & 0.247\,$\pm$\,0.033\\
65:35 LJ & $0.42$--$1.00$ & 1.41 & 0.182\,$\pm$\,0.004 & 0.090\,$\pm$\,0.004\\
65:35 WCA & $0.30$--$1.00$ & 1.56 & 0.106\,$\pm$\,0.004 & 0.064\,$\pm$\,0.004\\
\end{tabular}
\end{ruledtabular}
\end{table}
As expected from earlier studies\cite{bertheir_ljwca,banerjee2014, sharma2023}, the LJ systems show a faster increase in the dynamics (higher fragility) compared to the WCA systems. Between systems with MRCO and without MRCO the one with crystalline order shows higher fragility for both types of interactions. 

We next study the structure dynamics correlation using different structural order parameters. For each system the study is performed at the same degree of supercooling, the temperature where $\ta=10^{3}$ (marked in Fig.~\ref{fig:vft}). The order parameters considered in this section are the isotropic descriptors, namely the isotropic caging potential  $\beta\phi$, the modified isotropic caging potential  $\beta\phi^{M}$, and the isotropic two body excess entropy $S_2$. We also use the local energy $e_{\mathrm{loc}}$, the Voronoi free volume $v_{\mathrm{free}}$, together with the fourfold bond orientational order $|\psi_4|$. For cleaner statistics we only take one species (A particles) to calculate the correlation. However, we have checked that even if we use the B particles or all particles the results remain similar in nature. For obtaining the isotropic caging potential and the isotropic two body excess entropy we vary $r_{\max}$ (Eqs.~(\ref{eq:cage}) and (\ref{eq:S2})) in such a way that it gives the best structure dynamics correlation. While varying $r_{\max}$ we make sure that we cover the full neighbourhood shell. Thus, the cutoff is placed at the minima of the rdf, denoted by $m_{l}$, where $l=1,2,3,\dots$ labels the first, second, third, \dots\ minimum, respectively. For the isotropic parameters, the correlation is best for $m_{5}$, which corresponds to $r_{\max}=5.08\,\sigma_{AA}$ (50:50 LJ), $5.05\,\sigma_{AA}$ (50:50 WCA), $3.16\,\sigma_{AA}$ (65:35 LJ) and $3.13\,\sigma_{AA}$ (65:35 WCA).

\begin{figure}[t]
\centering
\includegraphics[width=\columnwidth]{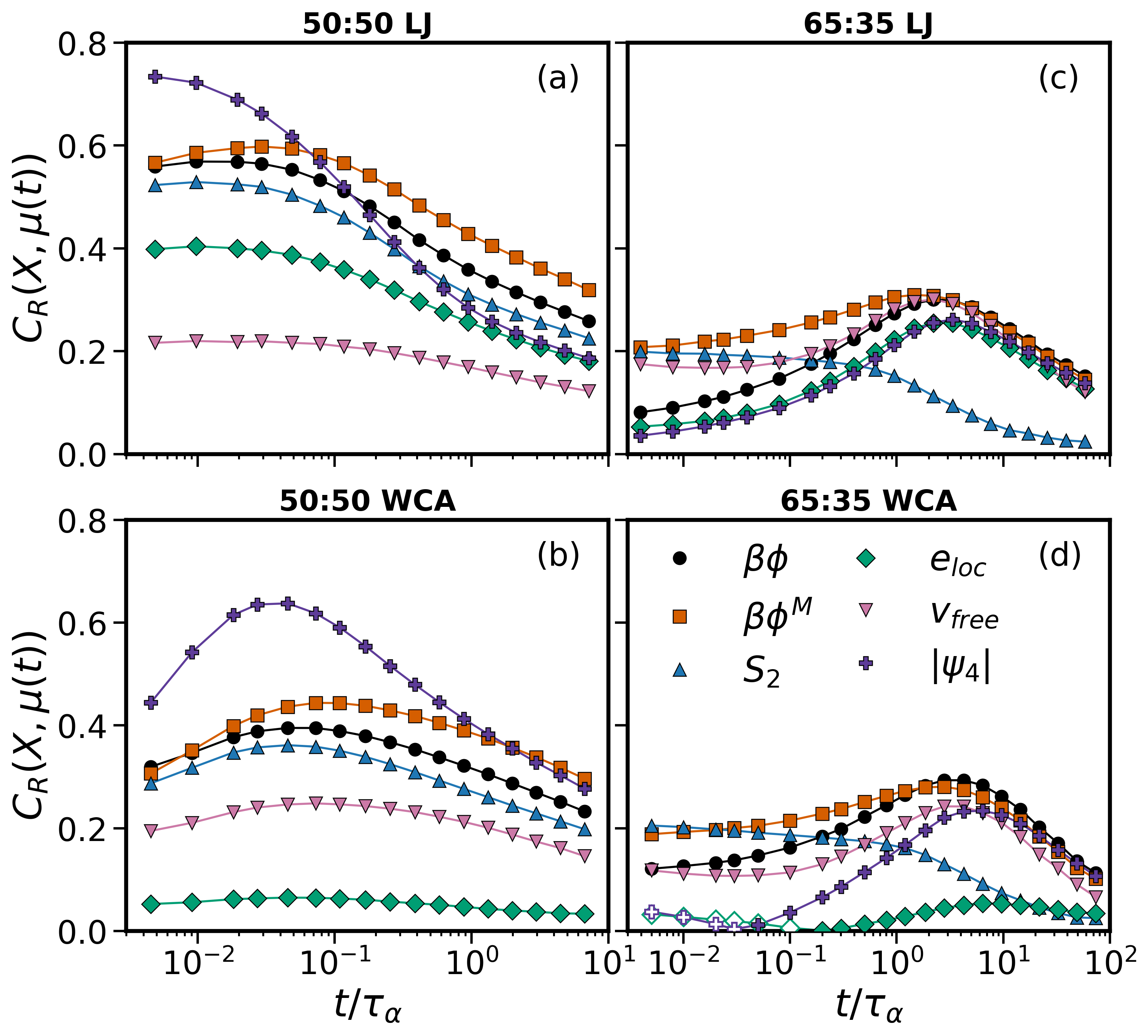}
\caption{Spearman rank correlation $\CR(X,\mu(t))$ between the bare ($L=0$) order parameters $X$ and mobility $\mu(t)$ as a function of $t/\ta$. The order parameters presented here are the isotropic caging potential ($\beta\phi$), the modified isotropic caging potential ($\beta\phi^{M}$), the isotropic two body excess entropy ($S_2$), the local energy ($e_{\mathrm{loc}}$), the Voronoi free volume ($v_{\mathrm{free}}$), and the fourfold bond orientational order ($|\psi_4|$). Systems: (a) 50:50 LJ, (b) 50:50 WCA, (c) 65:35 LJ, (d) 65:35 WCA; temperatures are listed in Table~\ref{tab:T}. Open symbols in (d) mark points where $\CR$ has the sign opposite to the expected one (Sec.~\ref{sec:spear}).}
\label{fig:radtime}
\end{figure}

Fig.~\ref{fig:radtime} shows the Spearman rank correlation $C_R(X,\mu)$ between each order parameter $X$ and the isoconfigurational mobility $\mu$ (Sec.~\ref{sec:mob}) as a function of time scaled by the $\alpha$ relaxation time $\tau_\alpha$. In general, the correlation between structure and dynamics is highest for the system with MRCO and an attractive potential. This is consistent with earlier suggestions that structure plays a stronger role in systems with MRCO\cite{tah2018}. Between the two MRCO systems, structure dynamics correlation is stronger for the one with the attractive potential, as also found in three dimensional systems\cite{sharma2023}.

\begin{figure}[t]
\centering
\includegraphics[width=\columnwidth]{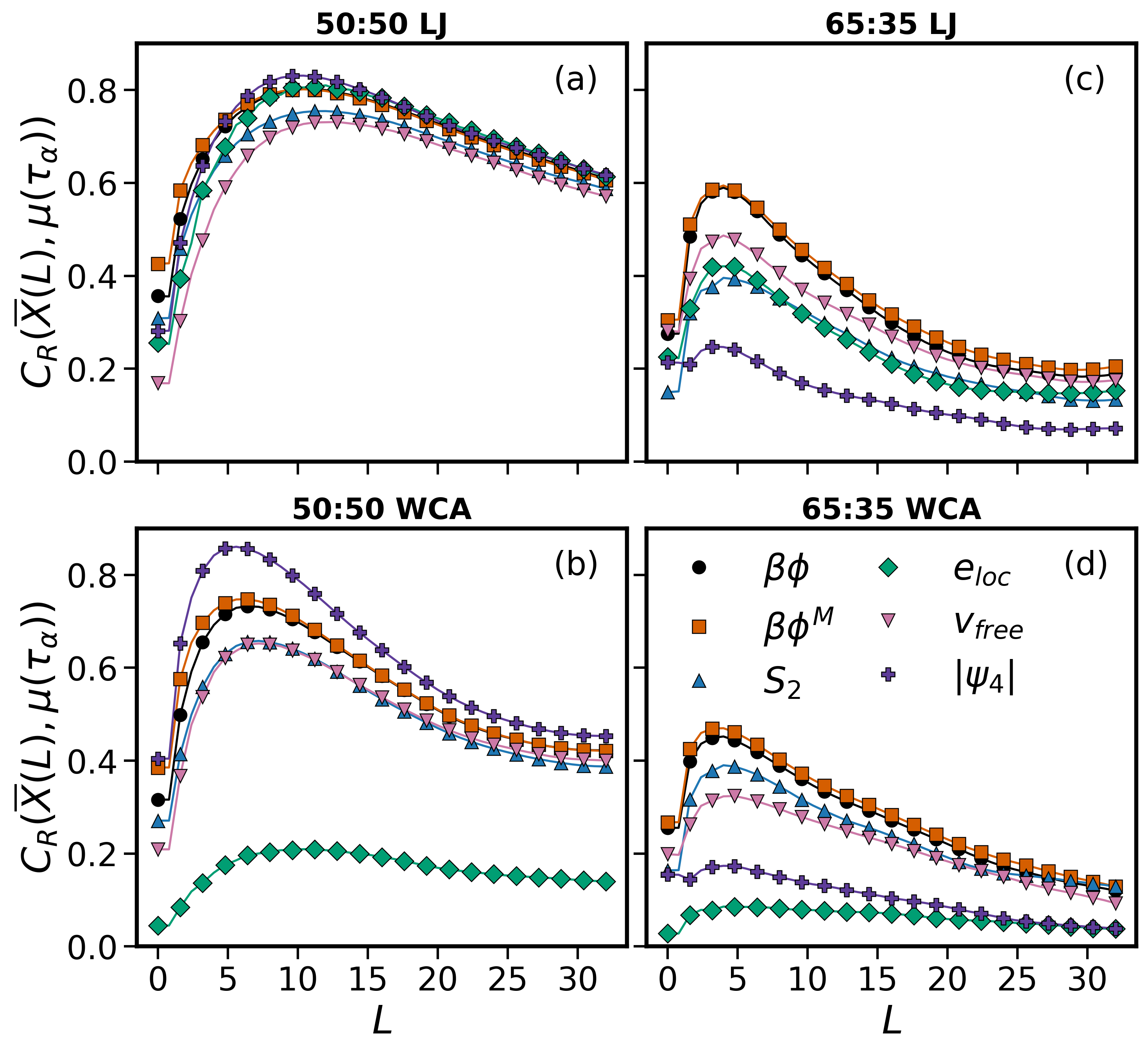}
\caption{Spearman rank correlation $C_R(\overline{X}(L),\mu(\tau_\alpha))$ between the coarse grained order parameters ${\overline X}(L)$ and the mobility $\mu(t)$ at $t=\tau_\alpha$, as a function of the coarse graining length $L$. The parameters are the same as in Fig.~\ref{fig:radtime}. Systems: (a) 50:50 LJ, (b) 50:50 WCA, (c) 65:35 LJ, (d) 65:35 WCA; temperatures are listed in Table~\ref{tab:T}.}
\label{fig:radL}
\end{figure}

In the 50:50 systems, $|\psi_4|$ correlates best with the short time dynamics. The isotropic caging potential  and its modified version also correlate well, and $v_{\mathrm{free}}$ correlates moderately. The local energy correlates moderately in the LJ system but poorly in the WCA system, again similar to the three dimensional results\cite{sharma2023}. We find that, in general, the correlation in the 50:50 systems peaks at a shorter time than in the 65:35 systems, suggesting that the correlation in the latter system, although weak, survives till a longer times.

As in earlier studies\cite{berthier2007, hocky2014, tong2018, coslovich2020, sharma2023, sahu2024, sharma2025}, the structure dynamics correlation decays at long times. At long times, the motion of a particle depends not only on its own structural properties but also on those of its neighbours: a particle in a shallow cage, or in a weakly ordered environment (high $S_2$), will move faster at long times only if its neighbours are also in similar environments. To include this effect we coarse grain each order parameter $X$ over a length $L$\cite{tong2018,tong2019,hocky2014,berthier2007,jack2014,dunleavy2015,sharma2023,boattini2021,zhen2022_free_volume},

\begin{equation}
\bar X_i(L)=\frac{\sum_{j:\,r_{ij}\le L}X_j\,e^{-r_{ij}/L}}{\sum_{j:\,r_{ij}\le L}e^{-r_{ij}/L}},
\label{eq:cg}
\end{equation}
\noindent
assuming that the influence of neighbours decays exponentially with distance. The sums run over all particles $j$ of both types within distance $L$ of particle $i$, including $i$ itself, and $L=0$ is defined as the bare value $\bar X_i(0)=X_i$. We use $L$ from $0$ up to half the box length ($L=32$), with $L$ in units of $\sigma_{AA}$.

Fig.~\ref{fig:radL} shows the Spearman correlation between the coarse grained order parameters $\bar X$ and the mobility at $\tau_\alpha$, $\mu(\tau_\alpha)$, as a function of $L$. In all systems the correlation first grows with $L$ and then varies nonmonotonically, with a maximum at $L=L_{\max}$, as in earlier studies\cite{sharma2025,tong2018,sanket2025}. The correlation is again higher in the MRCO systems, and highest for the MRCO system with the LJ potential. $L_{\max}$ is the same for all the order parameters studied here and varies from system to system, which suggests that $L_{\max}$ is a property of the system rather than of the order parameter. 
In the 50:50 LJ system, $v_{\mathrm{free}}$ correlates only moderately at $L=0$ but improves substantially with coarse graining, as observed previously\cite{zhen2022_free_volume,Saito2026_jump_rate}, and the same holds for the local energy. Overall, in the 50:50 LJ system most order parameters correlate well with the dynamics, especially after coarse graining. In the other systems, the correlation differs considerably between order parameters. In all systems the isotropic caging potential  and its modified version are the best performing isotropic order parameters. In the WCA systems the local energy remains the poorest predictor even after coarse graining. As expected for systems with MRCO, $|\psi_4|$ is a good predictor: it performs as well as the isotropic caging potential in the 50:50 LJ system and outperforms it in the 50:50 WCA system.

\begin{figure}[t]
\centering
\includegraphics[width=\columnwidth]{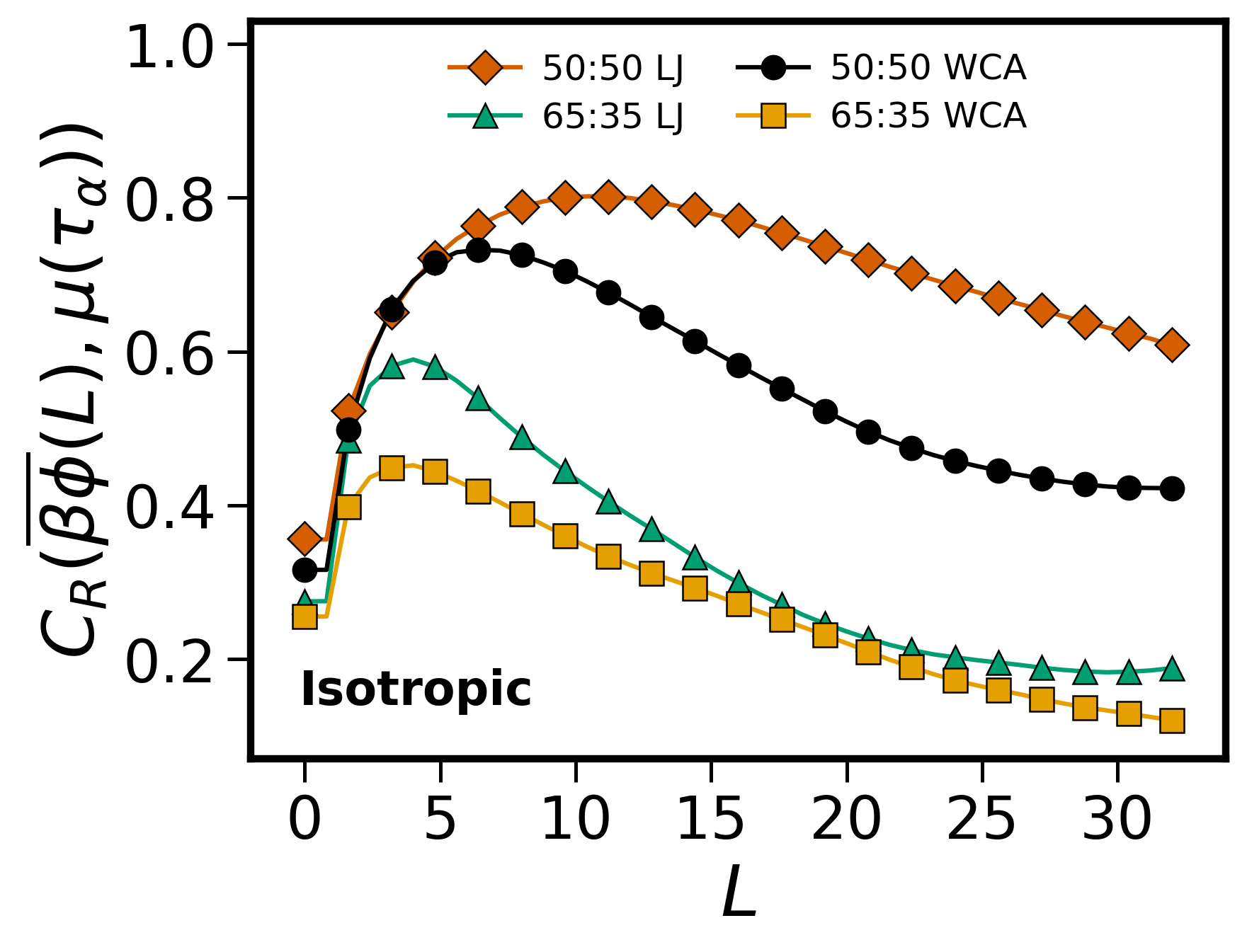}
\caption{Spearman rank correlation $C_R(\overline{\beta\phi}(L),\mu(\tau_\alpha))$ between the coarse grained isotropic caging potential  and the mobility $\mu(t)$ at $t=\tau_\alpha$, as a function of the coarse graining length $L$, compared for the four systems: 50:50 LJ, 50:50 WCA, 65:35 LJ, and 65:35 WCA; temperatures are listed in Table~\ref{tab:T}.}
\label{fig:radcomp}
\end{figure}
Next we compare the correlation between the isotropic caging potential  and the dynamics for the four systems (Fig.~\ref{fig:radcomp}).  Among systems with and without MRCO, those with MRCO exhibit higher correlation and larger $L_{\max}$. Among systems with attractive and repulsive potentials, those with attractive potentials exhibit higher correlation and larger $L_{\max}$. Thus, as stated earlier, the correlation and the $L_{\max}$ value are the highest for the 50:50 LJ system and lowest for the 65:35 WCA system. The system with MRCO having higher $L_{\max}$ is an interesting observation. As shown in an earlier study this also will lead to higher correlation length of the coarse grained order parameter\cite{sanket2025}. This implies that the length scale of the systems with MRCO is larger, which will be studied in detail in future work.  

\begin{figure*}[t]
\centering
\includegraphics[width=0.8\textwidth]{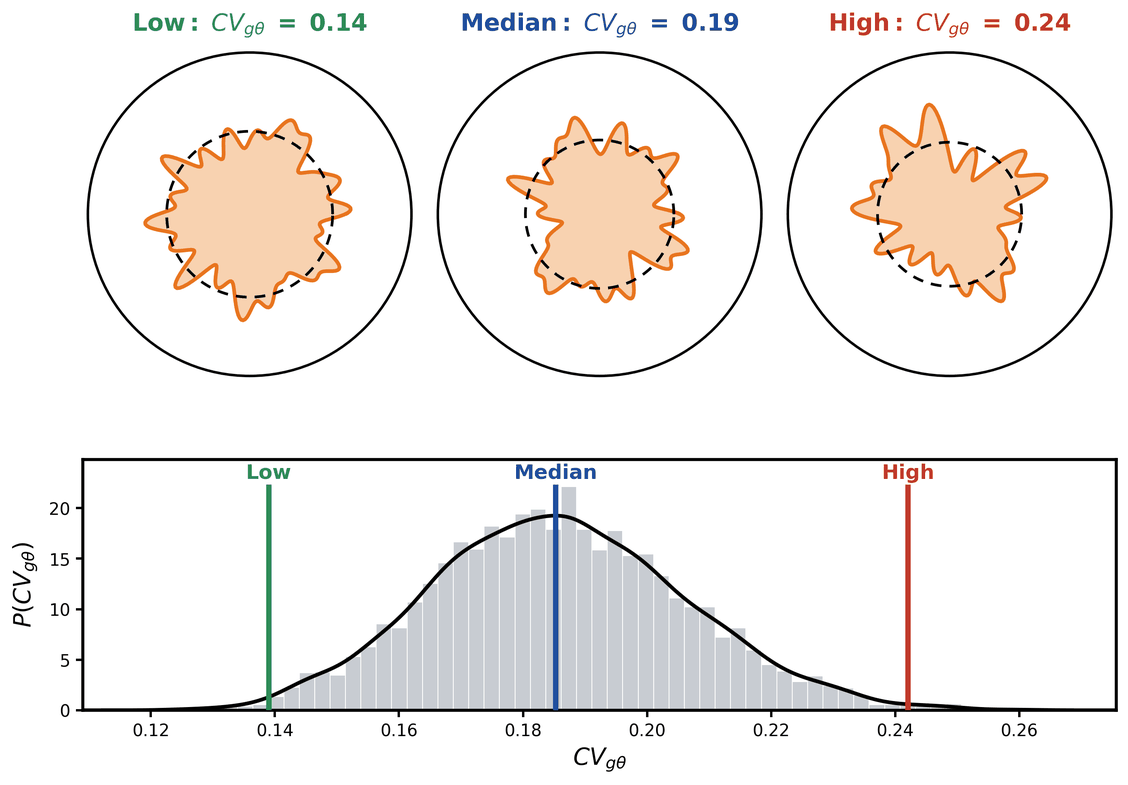}
\caption{Examples of the angular distribution function $g^{i}(\theta)$ of particles with low, median and high $CV_{g\theta}$ (Eq.~(\ref{eq:CV})) for 65:35 LJ. (Top) Polar representation of $g^{i}(\theta)$ (solid line) with its mean value (dashed circle). (Bottom) Distribution of $CV_{g\theta}$ over all particles; the vertical lines mark the particles shown above.}
\label{fig:CVex}
\end{figure*}

\subsection{Anisotropic order parameters}

Although the structure of a liquid is nearly isotropic at low density or high temperature, the angular order strengthens and extends to larger distances on cooling or compression\cite{sarika_PRL2002,steinhardt_boo_glass,zhang2020,singh2023}. The order parameters studied so far are isotropic, and, as recent studies have shown\cite{xia2023, zhang2020, zhang2024cage, singh2023, mishra2026}, including anisotropic information may provide additional insight. In Sec.~\ref{sec:aniso} we describe how to include anisotropic information in the pair distribution function, which is the key ingredient of the caging potential and the two body excess entropy. 
To quantify the angular order around particle $i$, we use the coefficient of variation of its angular distribution function $g^i(\theta)$,
\begin{equation}
CV^{i}_{g\theta} =\frac{s^i_g}{\bar g^i},
\label{eq:CV}
\end{equation}
where $\bar g^i$ and $s^i_g$ are the mean and standard deviation of $g^i(\theta)$ over the angle. $CV_{g\theta}$ is dimensionless. Because the local environment differs from particle to particle, $CV_{g\theta}$ has a distribution $P(CV_{g\theta})$, shown in the bottom panel of Fig.~\ref{fig:CVex}. It is a single broad peak with a median near $0.19$. To illustrate what the parameter captures, we select one particle from the low tail ($CV_{g\theta}=0.14$), one at the median ($0.19$) and one from the high tail ($0.24$), and plot their $g^i(\theta)$ as polar curves (Fig.~\ref{fig:CVex}, top panel). The dashed circle marks the mean $\bar g^i$, so the distance of the curve from the circle shows the angular fluctuation. The low $CV_{g\theta}$ particle has a nearly round outline, meaning its neighbours are spread fairly evenly in angle. As $CV_{g\theta}$ increases, the peaks and gaps become more pronounced, and for the high $CV_{g\theta}$ particle, $g^i(\theta)$ has a few sharp, high peaks separated by deep minima, meaning its neighbours are concentrated in a few directions. $CV_{g\theta}$ therefore distinguishes particles with a nearly isotropic neighbourhood from those with a strongly directional one.

This shows that the structure is anisotropic.
As we will show now, retaining the angular arrangement of the neighbours changes the picture. The anisotropic quantities (expressions are given in Sec.~\ref{sec:cage}) contain information that the isotropic ones cannot, because the integrands of $\beta\phi_\theta$ and $S_{2,\theta}$ are nonlinear in $g^i_{uv}(r,\theta)$. They therefore depend on the angular fluctuations of the neighbours and not only on their angular average, which is all that $\beta\phi$ and $S_2$ contain. The coefficient of variation $CV_{g\theta}$ quantifies these fluctuations directly and shows that the structure is anisotropic even in a liquid with no apparent order.

\begin{figure}[t]
\centering
\includegraphics[width=\columnwidth]{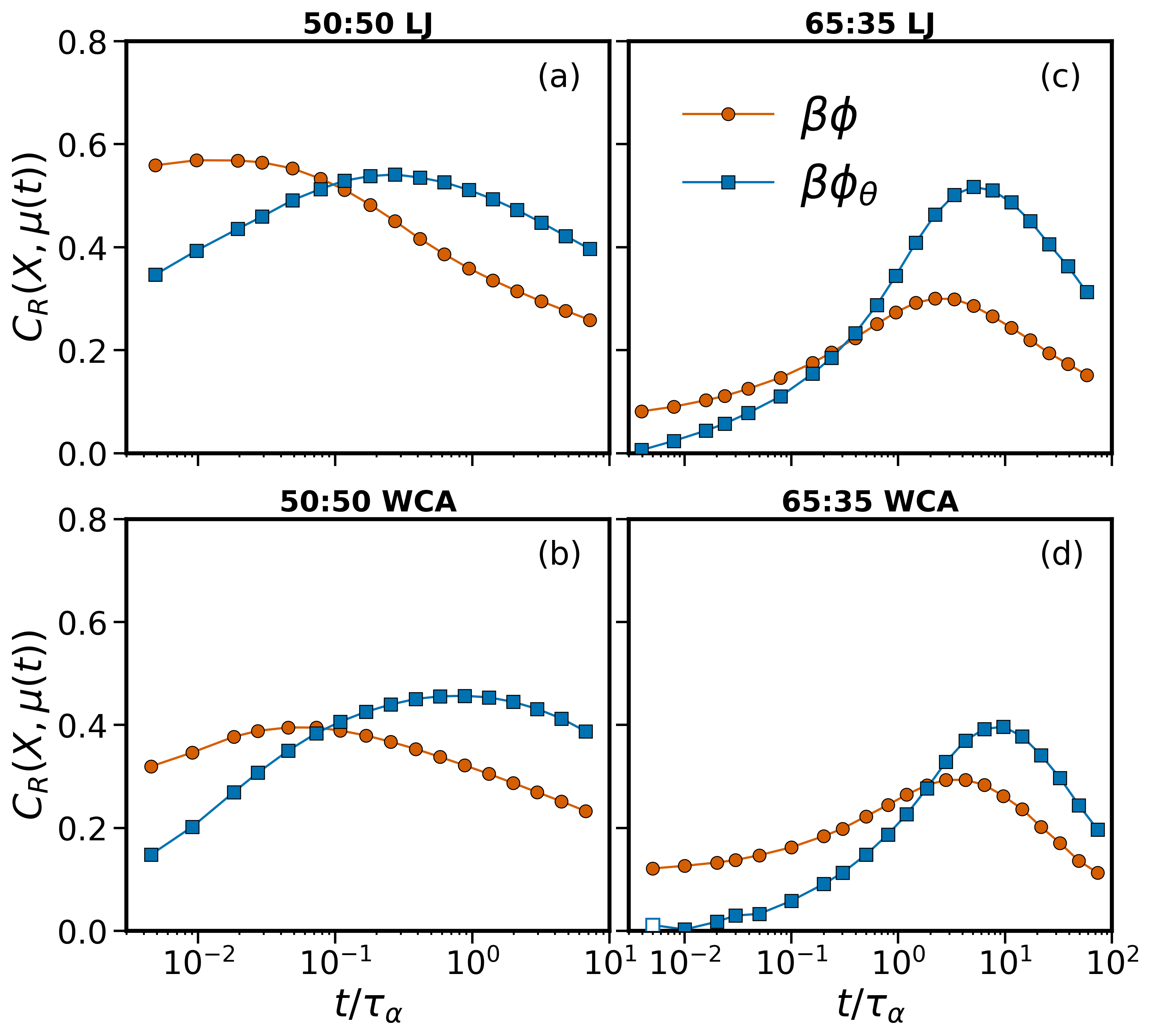}
\caption{Comparison of the isotropic and anisotropic caging potentials: Spearman rank correlation $C_R(X,\mu(t))$ between the bare ($L=0$) isotropic caging potential $\beta\phi$ and  the mobility $\mu(t)$, and the anisotropic caging potential $\beta\phi_\theta$ and the mobility, as a function of $t/\tau_\alpha$. Systems: (a) 50:50 LJ, (b) 50:50 WCA, (c) 65:35 LJ, (d) 65:35 WCA; temperatures are listed in Table~\ref{tab:T}. The open symbol in (d) marks a point where $C_R$ has the sign opposite to the expected one (Sec.~\ref{sec:spear}).}
\label{fig:anradtime}
\end{figure}

In Appendix~\ref{app:anisotropic} we compare the anisotropic order parameters, including $CV_{g\theta}$. Without coarse graining, the anisotropic caging potential correlates best in the 50:50 systems, and at long times in the 65:35 systems, while after coarse graining $CV_{g\theta}$ performs comparably or better. We therefore focus on the caging potential. Similar to the isotropic form, its correlation and $L_{\max}$ are highest for the 50:50 LJ system, so the two forms appear to give similar results. However, as we show below, the anisotropic form carries additional information that plays an important role in the dynamics.

Fig.~\ref{fig:anradtime} compares the Spearman rank correlation of the isotropic and anisotropic caging potentials with the dynamics as a function of time. The anisotropic caging potential changes the time dependence of the structure dynamics correlation. For the isotropic parameter, $\beta\phi$, the bare correlation (L=0) in the 50:50 systems is largest at short times and then drops, and in the 65:35 systems it peaks at a few $\tau_\alpha$. For $\beta\phi_\theta$, the correlation instead starts low and rises with time, peaks later, and in the 65:35 systems lies well beyond $\tau_\alpha$. The angular arrangement of the neighbours therefore carries information about the longer time dynamics that the radial caging potential does not. 
 
\begin{figure}[t]
\centering
\includegraphics[width=\columnwidth]{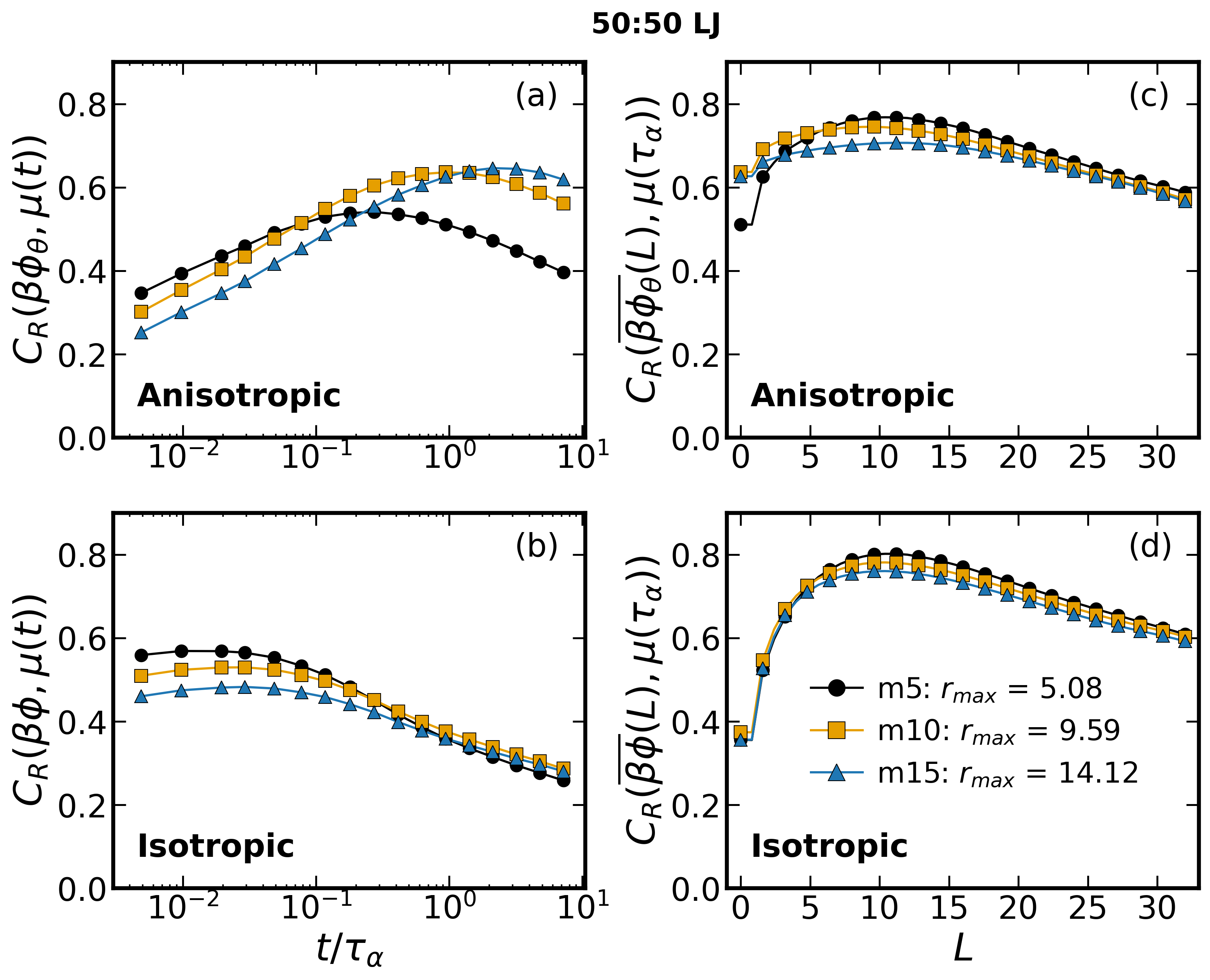}
\caption{Dependence on the integration range for the 50:50 LJ system: Spearman rank correlation $C_R$ between the caging potential and the mobility for different values of $r_{max}$ in Eq.~(\ref{eq:cage}) for the isotropic caging potential and in Eq.~(\ref{eq:cagetheta}) for the anisotropic caging potential. (a) Between bare ($L=0$) anisotropic caging potential $\beta\phi_\theta$ and $\mu(t)$ as a function of $t/\tau_\alpha$; (b) same as in (a) but for the isotropic caging potential $\beta\phi$. 
(c) Between coarse grained anisotropic caging potential  $\overline{\beta\phi_\theta}(L)$ and $\mu(\tau_\alpha)$ as a function of the coarse graining length $L$. (d)  same as in (c) but for the coarse grained isotropic caging potential  $\overline{\beta\phi}(L)$. The integrals are cut off at $r_{\max}=5.08$ (m5), $9.59$ (m10), and $14.12$ (m15), the positions of the fifth, tenth, and fifteenth minimum of the total $g(r)$.}
\label{fig:cut5050}
\end{figure}

\begin{figure}[t]
\centering
\includegraphics[width=\columnwidth]{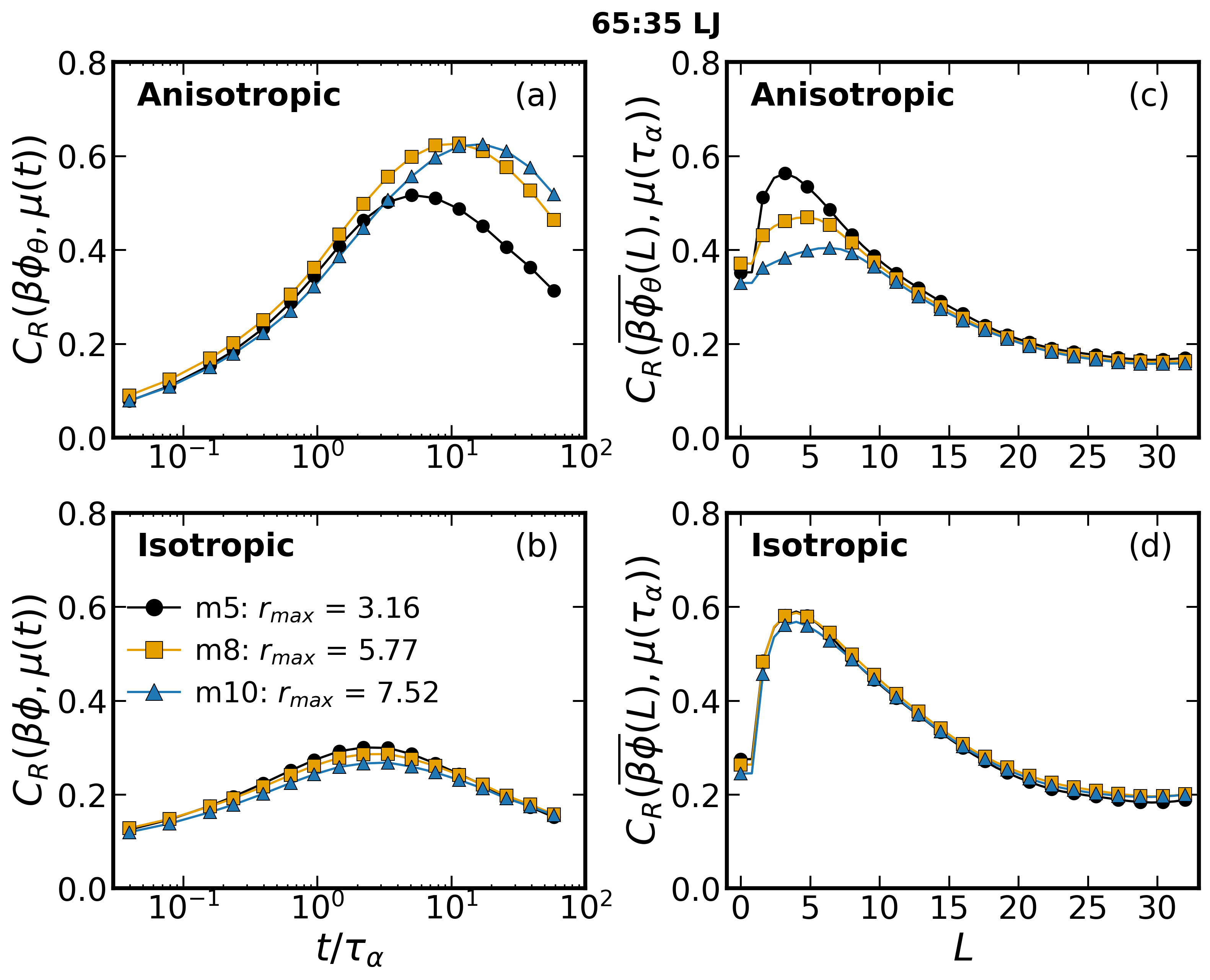}
\caption{Dependence on the integration range for the 65:35 LJ system: Spearman rank correlation $C_R$ between the caging potential and the mobility for different values of $r_{max}$ in Eq.~(\ref{eq:cage}) for the isotropic caging potential and in Eq.~(\ref{eq:cagetheta}) for the anisotropic caging potential. (a) Between bare ($L=0$) anisotropic caging potential $\beta\phi_\theta$ and $\mu(t)$ as a function of $t/\tau_\alpha$; (b) same as in (a) but for the isotropic caging potential $\beta\phi$. 
(c) Between coarse grained anisotropic caging potential  $\overline{\beta\phi_\theta}(L)$ and $\mu(\tau_\alpha)$ as a function of the coarse graining length $L$. (d)  same as in (c) but for the coarse grained isotropic caging potential  $\overline{\beta\phi}(L)$. The integrals are cut off at $r_{\max}=3.16$ (m5), $5.77$ (m8), and $7.52$ (m10), the positions of the fifth, eighth, and tenth minimum of the total $g(r)$.}
\label{fig:cut6535}
\end{figure}
For all systems, the upper cutoff of the $r$ integration in the caging potential, $r_{\max}$ (Eq.~(\ref{eq:cage})), is set at the fifth minimum of the respective $g(r)$, where the correlation between the isotropic caging potential and the dynamics is maximal.
We now analyse in detail how $r_{\max}$ affects the predictive power of the isotropic and anisotropic caging potentials. For this we use two systems, 50:50 LJ and 65:35 LJ. 

In Fig.~\ref{fig:cut5050}(a) the Spearman rank correlation between $\beta\phi_{\theta}$ and the mobility at different times, for different $r_{\max}$ values, is shown for the 50:50 LJ system. As $r_{\max}$ increases, the correlation at long times increases, and the time at which the correlation peaks also increases. This is the opposite of the behaviour of $\beta\phi$ (Fig.~\ref{fig:cut5050}(b)): there, increasing $r_{\max}$ lowers the correlation at short times, while at long times it is independent of $r_{\max}$. As discussed before, the correlation of $\beta\phi$ is highest at short times.

\begin{figure}[t]
\centering
\includegraphics[width=\columnwidth]{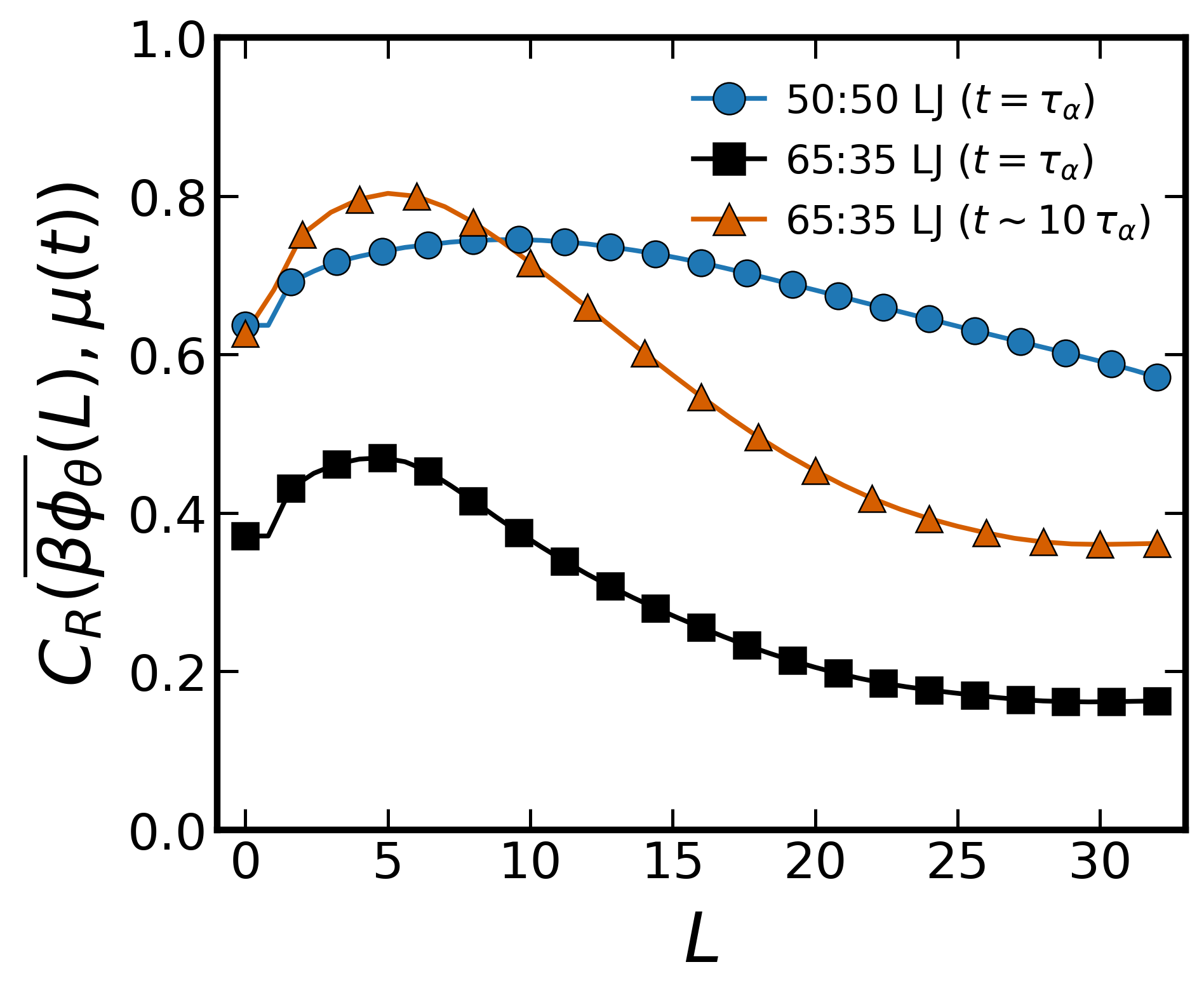}
\caption{Spearman rank correlation $C_R(\overline{\beta\phi_\theta}(L),\mu(t))$ between the coarse grained anisotropic caging potential and the mobility $\mu(t)$, as a function of the coarse graining length $L$. Circles: 50:50 LJ at $t=\tau_\alpha$ with $r_{\max}=9.59$ (m10). Squares and triangles: 65:35 LJ with $r_{\max}=5.77$ (m8) at $t=\tau_\alpha$ and $t\approx10\,\tau_\alpha$, respectively.}
\label{fig:cutcomp}
\end{figure}

\begin{figure*}[t]
\centering
\includegraphics[width=\textwidth]{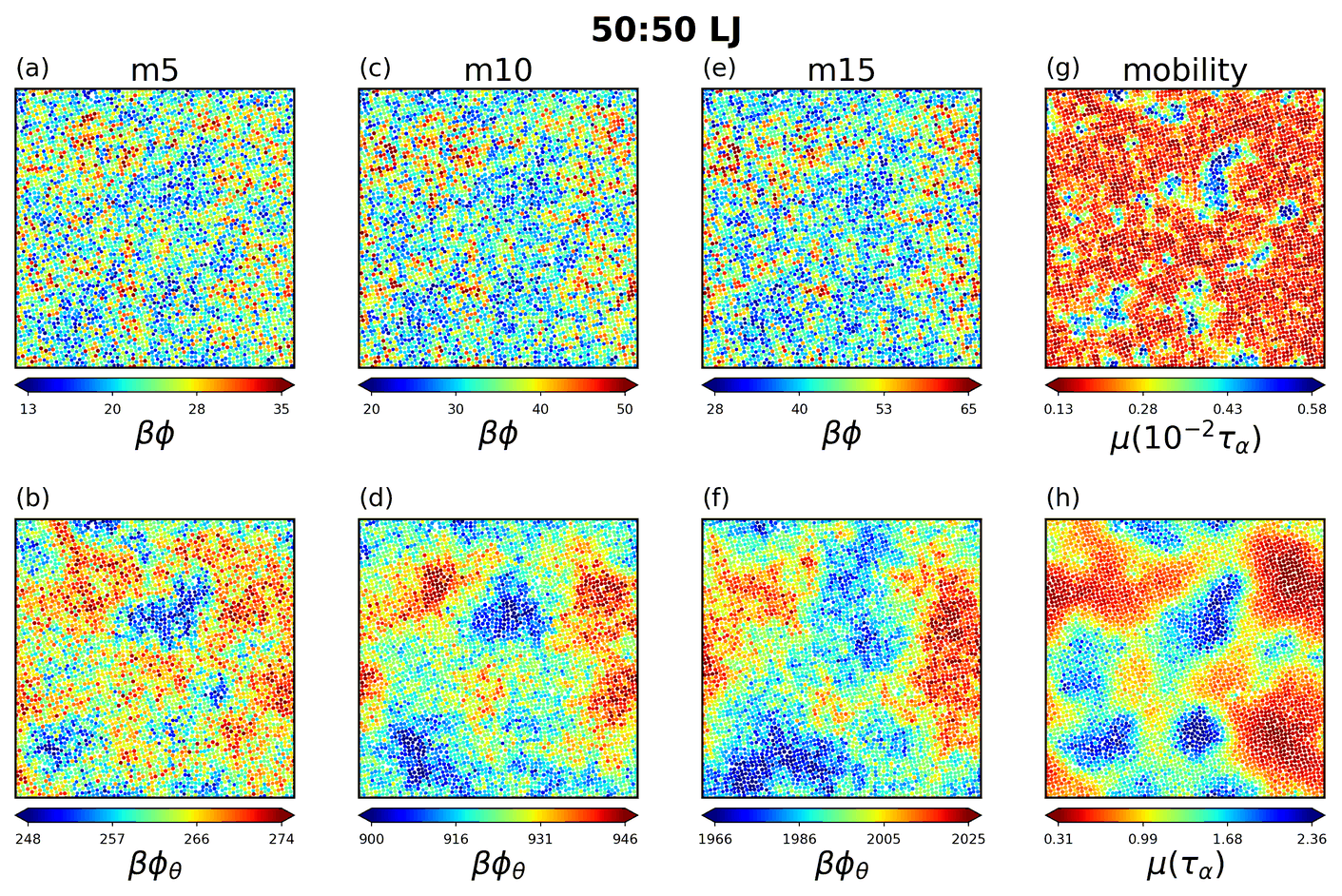}
\caption{50:50 LJ at $T=0.53$ (one configuration). Top row: (a,c,e) isotropic caging potential  $\beta\phi$  ; bottom row: (b,d,f) anisotropic caging potential $\beta\phi_\theta$, computed with cutoffs $r_{\max}=5.08$ (m5), $9.59$ (m10), and $14.12$ (m15), the positions of the fifth, tenth, and fifteenth minimum of $g(r)$. Rightmost column: (g) short time mobility $\mu(10^{-2}\tau_\alpha)$ and (h) long time mobility $\mu(\tau_\alpha)$. The mobility color scale is reversed for easier comparison with the caging potentials.}
\label{fig:mapsLJ5050}
\end{figure*}

Next we study how $r_{\max}$ affects the coarse grained order parameter and its correlation with the dynamics. For $\beta\phi_{\theta}$, the correlation $C_R(\overline{\beta\phi_{\theta}},\mu(\tau_{\alpha}))$ at $L=0$ grows with increasing $r_{\max}$ (Fig.~\ref{fig:cut5050}(c)), which is not the case for $\beta\phi$ (Fig.~\ref{fig:cut5050}(d)). This is visible in the heat maps of Fig.~\ref{fig:mapsLJ5050}, where we plot the isotropic and anisotropic order parameters for different $r_{\max}$ values. The heat map of $\beta\phi$ changes little with $r_{\max}$, whereas that of $\beta\phi_{\theta}$ develops patches resembling those in the longer time mobility heat map. This explains the higher structure dynamics correlation at $L=0$ and  suggests that anisotropy at longer length scales carries information relevant to the long time dynamics.

The nonmonotonicity of the correlation with respect to $L$ also weakens as $r_{\max}$ increases (Fig.~\ref{fig:cut5050}(c)); this weakening is much less prominent for $\beta\phi$ (Fig.~\ref{fig:cut5050}(d)). Thus, for the anisotropic order parameter, integrating over a longer range partly plays a role similar to coarse graining. This is seen in Fig.~\ref{fig:mapscganiso} of Appendix~\ref{app:coarse_maps}, which shows the caging potential as a function of $L$ for $r_{\max}=5.08$, $9.59$ and $14.12\,\sigma_{AA}$: for larger $r_{\max}$, patches develop at smaller $L$. The effect is much weaker, almost absent, for the isotropic order parameter (Fig.~\ref{fig:mapscgrad} in Appendix~\ref{app:coarse_maps}). This indicates that the anisotropic caging potential contains more information about long range correlations in the liquid.

\begin{figure*}[t]
\centering
\includegraphics[width=\textwidth]{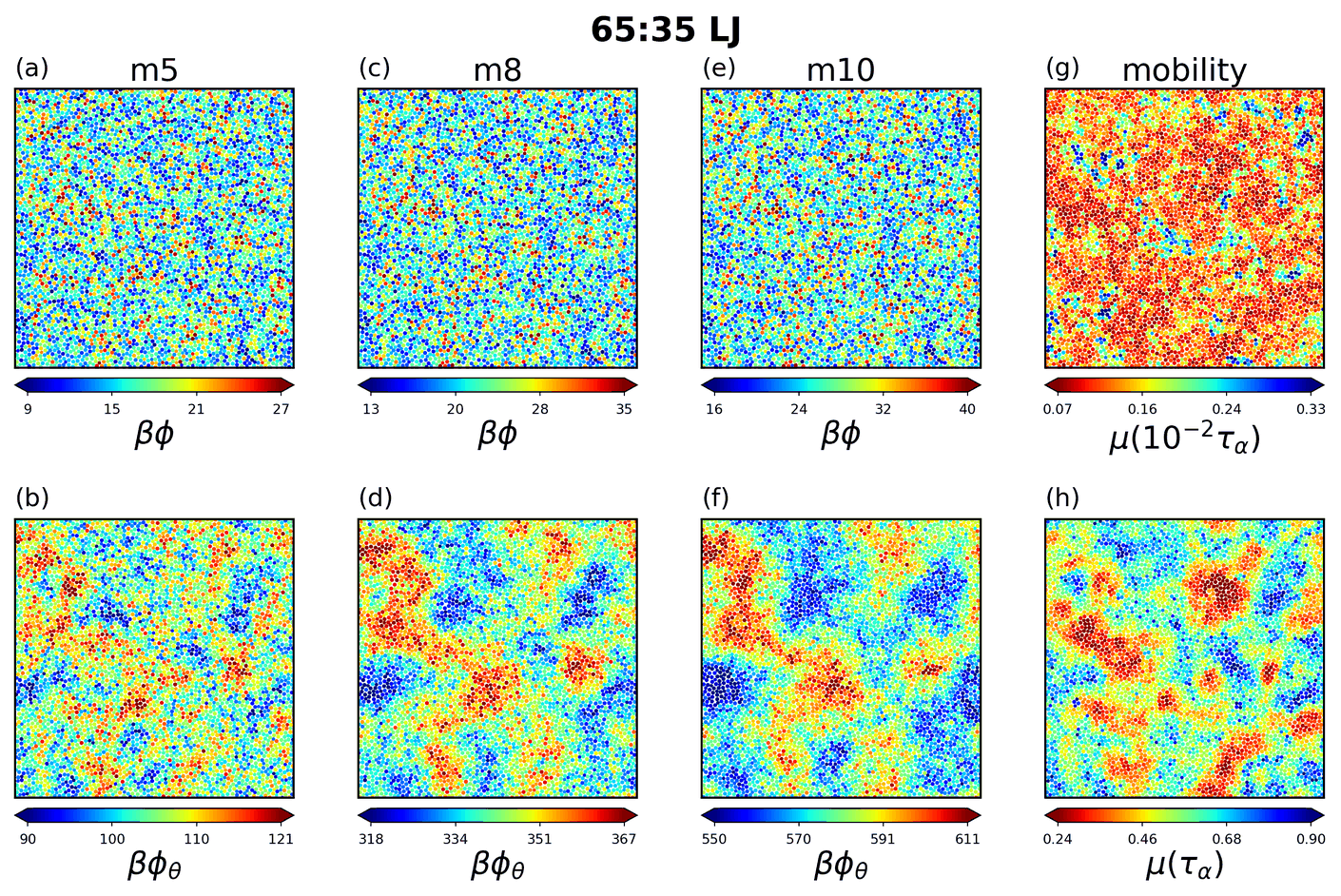}
\caption{65:35 LJ at $T=0.48$ (one configuration). Top row: (a,c,e) isotropic caging potential  $\beta\phi$  ; bottom row: (b,d,f) anisotropic caging potential $\beta\phi_\theta$, computed with cutoffs $r_{\max}=3.16$ (m5), $5.77$ (m8), and $7.52$ (m10), the positions of the fifth, eighth, and tenth minimum of $g(r)$. Rightmost column: (g) short time mobility $\mu(10^{-2}\tau_\alpha)$ and (h) long time mobility $\mu(\tau_\alpha)$ . The mobility color scale is reversed for easier comparison with the caging potentials.}
\label{fig:mapsLJ6535}
\end{figure*}

We perform the same analysis for the 65:35 LJ system (Fig.~\ref{fig:cut6535}). The correlation between $\beta\phi_\theta$ and the dynamics rises until about $10\tau_\alpha$ and then decreases (Fig.~\ref{fig:cut6535}(a)). With increasing $r_{\max}$ the maximum becomes higher and moves to later times. For $\beta\phi$, in the range shown (Fig.~\ref{fig:cut6535}(b)), the correlation drops as $r_{\max}$ increases. As a function of $L$ (Figs.~\ref{fig:cut6535}(c) and (d)), we observe the same trends as for the 50:50 LJ system: the nonmonotonic $L$ dependence of the anisotropic order parameter weakens with increasing $r_{\max}$. So, primarily for the anisotropic order parameter, increasing $r_{\max}$ reduces the effect of coarse graining.

Fig.~\ref{fig:mapsLJ6535} shows the heat maps of the isotropic and anisotropic order parameters, together with the mobility, for different $r_{\max}$ in the 65:35 LJ system. For the same $r_{\max}$, the patches of the anisotropic caging potential are larger than those of the isotropic one, and they grow with $r_{\max}$. These patches match the  long time mobility patches, which leads to a higher structure dynamics correlation at longer time. This result clearly demonstrates that even for systems without MRCO the anisotropic order parameter can capture structural differences at longer lengthscales, which eventually affect the long time dynamics.

Most importantly, we also find that incorporating anisotropy into the order parameter for the system without MRCO not only moves the correlation to a longer time but also substantially increases the structure dynamics correlation, especially when $r_{\max}$ increases. This effect is not as strong in the system with MRCO. To compare the two kinds of systems, we examine the dependence on $L$ of the correlation between the anisotropic caging potential and the dynamics. For each system we choose $r_{\max}$ as the smallest range that gives the highest correlation: $r_{\max}=9.59\,\sigma_{AA}$ (m10) for the 50:50 system and $r_{\max}=5.77\,\sigma_{AA}$ (m8) for the 65:35 system. These correlations are normally computed with the dynamics at $t=\tau_\alpha$. For the 50:50 system, this is close to the time at which the correlation is maximal, whereas for the 65:35 system the correlation is maximal at $t\approx10\tau_\alpha$. Fig.~\ref{fig:cutcomp} shows that at $t=\tau_\alpha$ the structure dynamics correlation of the system with MRCO is higher than that of the system without MRCO. However, if we instead compare the correlations at their respective maxima, which, as discussed before, occur at different times, the correlation is similar in the two systems. This indicates that anisotropy plays a bigger role in the system without MRCO.

\section{Conclusions}
\label{sec:concl}
We study the correlation between local structural properties and particle mobility in four two dimensional Kob Andersen type binary mixtures, for 50:50 and 65:35 compositions interacting via LJ and WCA potentials. The 50:50 mixtures develop medium range crystalline order (MRCO) with square symmetry, whereas the 65:35 mixtures are disordered. Structural order is characterised by the caging potential, the two body excess entropy, the local energy, the Voronoi free volume and the fourfold bond orientational order $|\psi_4|$.

Our study shows that, for the isotropic structural parameters, structure dynamics correlation depends systematically on the system. It is higher in the attractive (LJ) systems than in the repulsive (WCA) ones, and higher in the systems with MRCO than in the disordered ones. We also find that the caging potential is the most consistent predictors across all four systems. As in earlier studies\cite{berthier2007, hocky2014, tong2018, coslovich2020, sharma2023, sahu2024, sharma2025}, the bare correlations decay at long times. This is because long time dynamics depends not only on the environment of the particle but also on its neighbours. Coarse graining the structural order parameter over a length $L$\cite{tong2018,tong2019,hocky2014,berthier2007,jack2014,dunleavy2015,sharma2023,boattini2021,zhen2022_free_volume} strongly increases the correlation but in a nonmonotonic fashion with a maximum at $L_{\max}$\cite{tong2018,sharma2025,sanket2025}. 
The optimal coarse graining length $L_{\max}$ is larger in the ordered and attractive systems.
We find that $L_{\max}$ within a given system is common to all order parameters, which suggests that it is a property of the system rather than of the order parameter. 

Most importantly, we show that retaining the angular arrangement of the neighbours changes the picture. The anisotropic caging potential $\beta\phi_\theta$ correlates with the mobility at later times than $\beta\phi$, and in the 65:35 systems it reaches its maximum at about $10\tau_\alpha$. We also show that increasing the integration range $r_{\max}$, i.e.\ including the angular information of more particles in the neighbourhood, shifts the correlation of $\beta\phi_\theta$ with dynamics to even longer times and raises the correlation of the bare ($L=0$) order parameter, so that for large $r_{\max}$ further coarse graining improves it only marginally. This does not happen for the isotropic caging potential. For the anisotropic quantity, integrating over a longer range therefore partly plays the role that coarse graining plays for the isotropic one. Together, these results show that the angular arrangement of the neighbours carries information about the longer time dynamics compared to the radial caging potential both in systems with and without MRCO.

Moreover, the angular arrangement of the neighbours improves the structure dynamics correlation substantially more in the systems without MRCO than in those with MRCO and this further increases with increase in $r_{\max}$. If, instead of comparing the correlations of the two kinds of systems at the same time ($\tau_\alpha$), we compare them at their respective maxima, which occur at different times, then for the anisotropic caging potential both kinds of systems show a similar correlation. The large difference between the two in the predictive power of the isotropic caging potential disappears when anisotropy is taken into account. Thus, once anisotropic information is included, the caging potential is as good a predictor of the dynamics in a system without MRCO as it is in a system with MRCO.

In the 80:20 LJ system (see Appendix~\ref{app:LJ8020}), in which MRCO (hexatic order) is present, we find that, except for the hexatic order parameter, several other structural order parameters show a large but unphysical correlation with the mobility, i.e.\ opposite to the physical expectation. The hexatic particles have low mobility but high local energy, large free volume and a shallow caging potential, and this effect is enhanced when anisotropy is included. We also find that a recently proposed method of incorporating anisotropy into structural order parameters\cite{xia2023} works well even for this system. Our analysis shows that this is because that method incorporates the temporal evolution of the structure together with the dynamics. In the present work, in contrast, the structure is calculated from a single snapshot, and we study how well the initial structure predicts the subsequent dynamics.

Finally, our results show that the structural information relevant for the long time dynamics is carried by the angular arrangement of the neighbours beyond the first shell, and that the weaker coupling seen in disordered systems with radial order parameters partly reflects the information used and not the absence of a structural control of the dynamics. The anisotropic caging potential is interpretable and requires only particle coordinates, so it can in principle be applied to colloidal experiments. It will also be interesting to study the structural length scale for the isotropic and the anisotropic order parameters and to compare its growth with the dynamic length scale, which we will do in a future study.

\section{Acknowledgments}
S.M.B. acknowledges funding from ANRF and CSIR NCL Pune and thanks CSIR-4PI for computational facilities. M.S. acknowledges CSIR for the research fellowship. The authors thank Ratimanasee Sahu and Vijayakumar Chikkadi for discussions. 

\section{Data Availability}
The data that support the findings of this study are available from the corresponding author upon reasonable request.

\begingroup

\appendix

\section{Anisotropic order parameters and their correlation with dynamics }
\label{app:anisotropic}

We next repeat the analysis with the anisotropic order parameters of Sec.~\ref{sec:cage}: the anisotropic caging potential $\beta\phi_{\theta}$, its modified version $\beta\phi^{M}_{\theta}$, the anisotropic two body excess entropy $S_{2,\theta}$ and $CV_{g\theta}$. In Fig.~\ref{fig:antime} we plot the Spearman rank correlation $\CR(X,\mu)$ between the bare ($L=0$) anisotropic order parameters $X$ and the isoconfigurational mobility $\mu$ as a function of $t/\ta$. The time dependence differs from that of the isotropic order parameters. As discussed in the main text, compared to the isotropic order parameters, the anisotropic order parameters correlate more with longer time dynamics.
For the isotropic order parameters, the correlation in the 50:50 systems is largest at short times and then drops, and in the 65:35 systems it peaks at a few $\ta$. For the anisotropic caging potential, in contrast, the correlation increases with time at short times in all the systems.
In the 50:50 systems it has a broad maximum and then decreases slowly. In the 65:35 systems the correlation is very low at short times and rises much more sharply. Thus the time of the maximum moves to later times, and in the 65:35 systems it lies well beyond $\ta$, where the isotropic caging potential has its maximum. This shows that the angular arrangement of the neighbours carries information on the long time dynamics that the isotropic caging potential does not. Among the anisotropic order parameters, the anisotropic caging potential correlates the best.

\begin{figure}[t]
\centering
\includegraphics[width=\columnwidth]{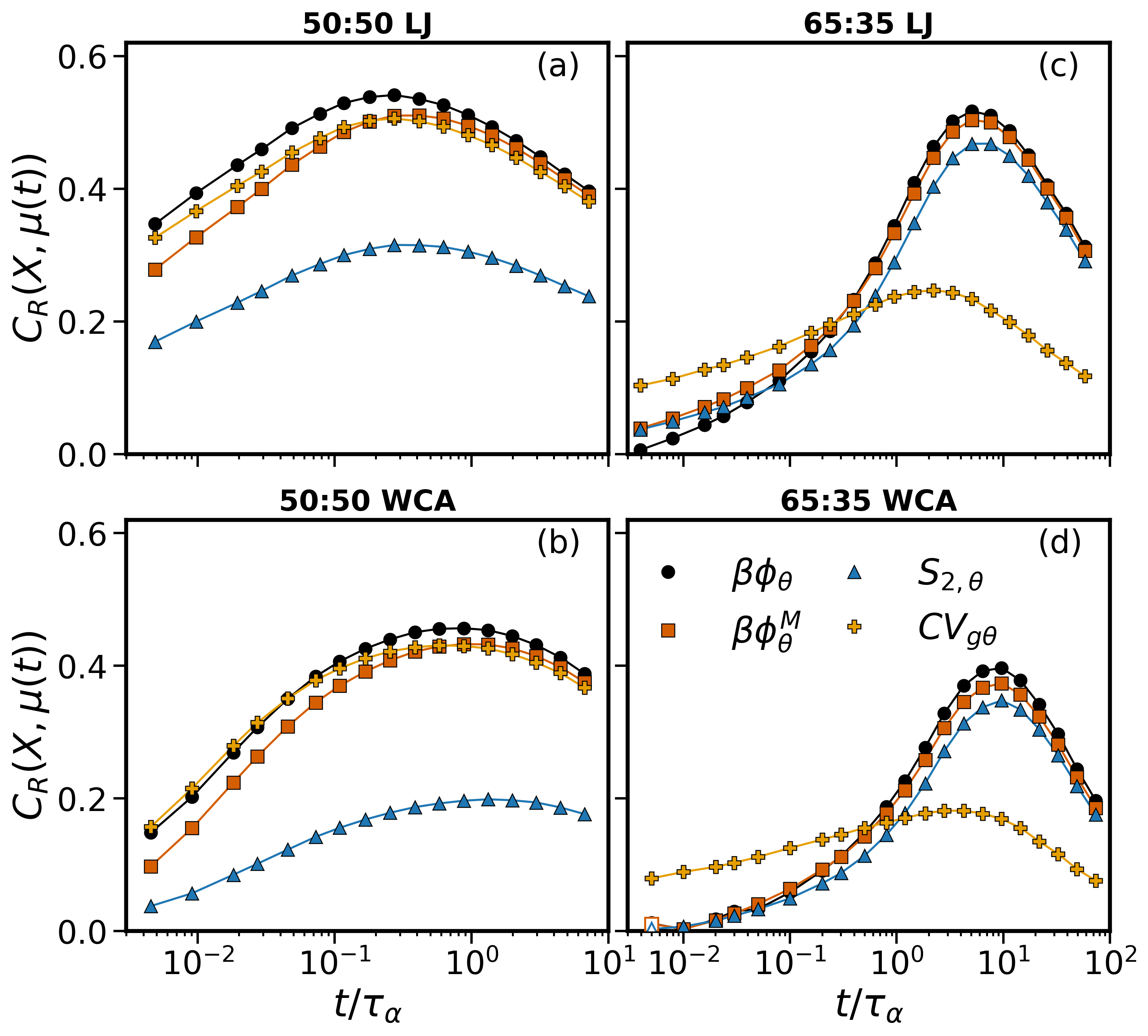}
\caption{Spearman rank correlation $C_R(X,\mu(t))$ between the bare ($L=0$) anisotropic order parameters $X$ and the mobility $\mu(t)$ as a function of $t/\tau_\alpha$: the anisotropic caging potential ($\beta\phi_\theta$), the modified anisotropic caging potential ($\beta\phi_\theta^{M}$), the anisotropic two body excess entropy ($S_{2,\theta}$), and the coefficient of variation of $g^{i}(\theta)$ ($CV_{g\theta}$). Systems: (a) 50:50 LJ, (b) 50:50 WCA, (c) 65:35 LJ, (d) 65:35 WCA; temperatures are listed in Table~\ref{tab:T}. The open symbol in (d) marks a point where $C_R$ has the sign opposite to the expected one (Sec.~\ref{sec:spear}).}
\label{fig:antime}
\end{figure}

As for the isotropic order parameters, to include the effect of the neighbours we coarse grain the anisotropic order parameters (Eq.~(\ref{eq:cg})), and in Fig.~\ref{fig:anL} we plot $\CR(\overline X,\mu(\ta))$ as a function of the coarse graining length $L$. We find that for all the systems the correlation first grows with $L$ and then shows a nonmonotonic behaviour with a maximum at $L=\Lmax$, as in the isotropic case. The gain from coarse graining, however, is different for the different order parameters. Like in the isotropic case, the values of $\Lmax$ for the different anisotropic order parameters are similar and depend on the system. 

\begin{figure}[t]
\centering
\includegraphics[width=\columnwidth]{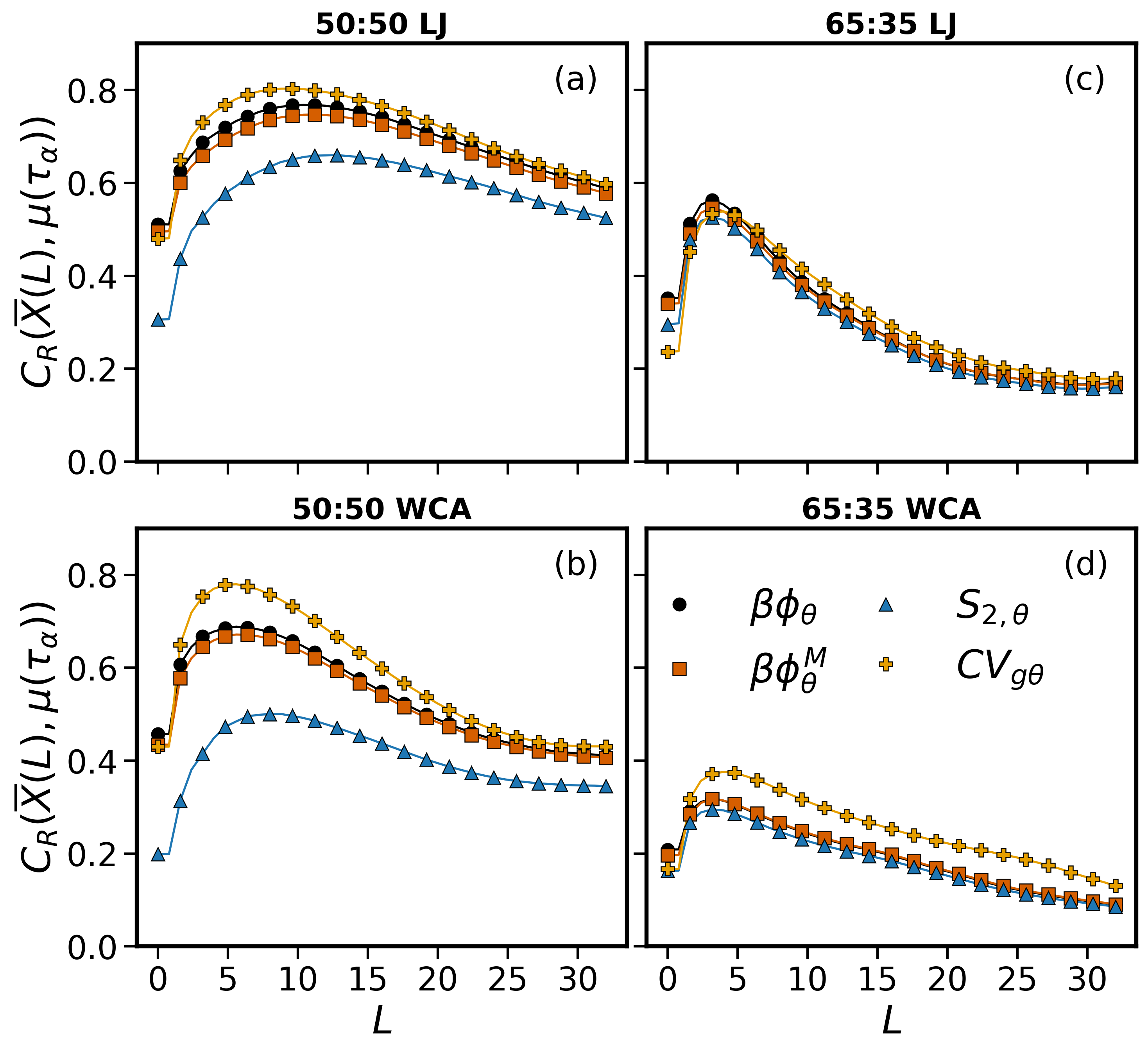}
\caption{Spearman rank correlation $C_R(\overline{X}(L),\mu(\tau_\alpha))$ between the coarse grained anisotropic order parameters, same as in Fig.~\ref{fig:antime}, and the mobility $\mu(t)$ at $t=\tau_\alpha$, as a function of the coarse graining length $L$. Systems: (a) 50:50 LJ, (b) 50:50 WCA, (c) 65:35 LJ, (d) 65:35 WCA; temperatures are listed in Table~\ref{tab:T}.}
\label{fig:anL}
\end{figure}

Next we compare the correlation between the anisotropic caging potential and the dynamics for the four systems (Fig.~\ref{fig:ancomp}). As for the isotropic caging potential, the systems with MRCO exhibit a higher correlation and a higher $\Lmax$ than the systems without MRCO, and the systems with the attractive potential exhibit a higher correlation and a higher $\Lmax$ value than those with the repulsive potential; thus the interpretation given for the isotropic applies here as well. However, there is one important difference. For the anisotropic order parameters, the correlation in the 65:35 systems grows substantially at longer times. 

\begin{figure}[t]
\centering
\includegraphics[width=\columnwidth]{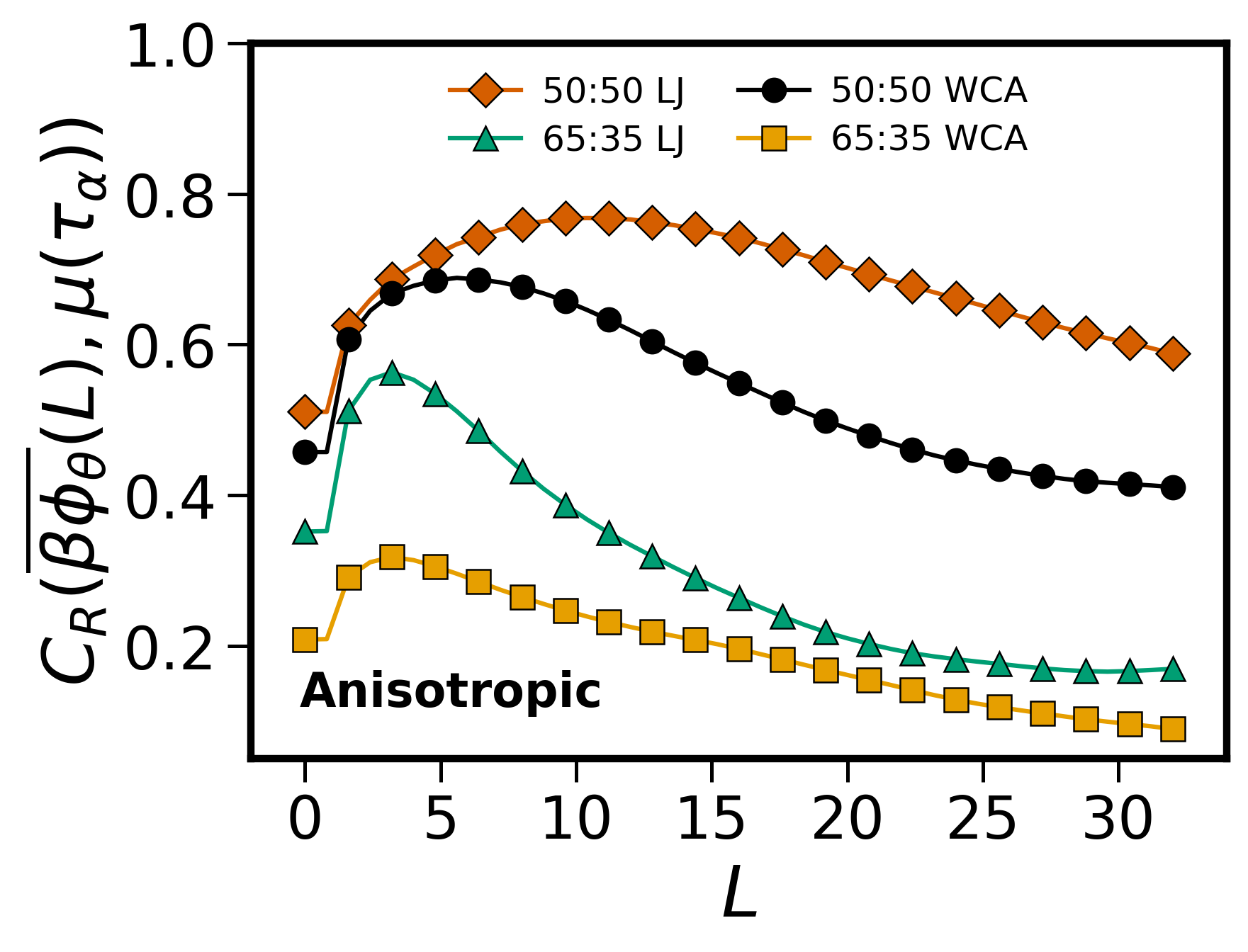}
\caption{Spearman rank correlation $C_R(\overline{\beta\phi_\theta}(L),\mu(\tau_\alpha))$ between the coarse grained anisotropic caging potential and the mobility $\mu(t)$ at $t=\tau_\alpha$, as a function of the coarse graining length $L$, compared for the four systems: 50:50 LJ, 50:50 WCA, 65:35 LJ, and 65:35 WCA; temperatures are listed in Table~\ref{tab:T}.}
\label{fig:ancomp}
\end{figure}

\section{Coarse graining versus integration range: visual picture}
\label{app:coarse_maps}
Figure~\ref{fig:cut5050}(c) shows that the correlation of the anisotropic caging potential with the mobility depends on $L$ much less when the integration range $r_{\max}$ is large, whereas the isotropic caging potential, Fig.~\ref{fig:cut5050}(d), keeps its strong $L$ dependence for all $r_{\max}$. To visualize this directly, we show in Figs.~\ref{fig:mapscganiso} and~\ref{fig:mapscgrad} the particle level heat maps of $\beta\phi_{\theta}$ and $\beta\phi$, respectively, for one configuration of 50:50 LJ, for $r_{\max}=5.08$ (m5), $9.59$ (m10) and $14.12\,\sigma_{AA}$ (m15), for different values of $L$ ($L$ = 0 to 15). Each panel has its own colour scale, so the figures compare the spatial patterns, not the amplitudes. For the anisotropic quantity with m5, the bare map is speckled and weak patch formation can be seen; coarse graining changes it strongly, with well defined domains at $L=3$ that grow and merge up to $L=15$, in line with the increase of $C_R$ (Fig.~\ref{fig:cut5050}(c)). For m10 the patches are already present at $L=0$ and coarse graining only smooths and slightly enlarges them, and for m15 the large domains are fully formed at $L=0$ and coarse graining mainly smooths them, which matches the nearly flat $C_R$ of m15 in Fig.~\ref{fig:cut5050}(c). These patches resemble the long time mobility patches shown in Fig.~\ref{fig:mapsLJ5050}. The isotropic quantity behaves differently: its raw maps are speckled for all three ranges, and patches appear only after coarse graining and keep growing with $L$ up to $L=15$ for m5, m10 and m15, with similar maps at a given $L$ for the three ranges. This agrees with Fig.~\ref{fig:cut5050}(d), where all curves start from a similar low value and reach a similar maximum value, independent of $r_{\max}$. 

\begin{figure*}[t]
\centering
\includegraphics[width=\textwidth]{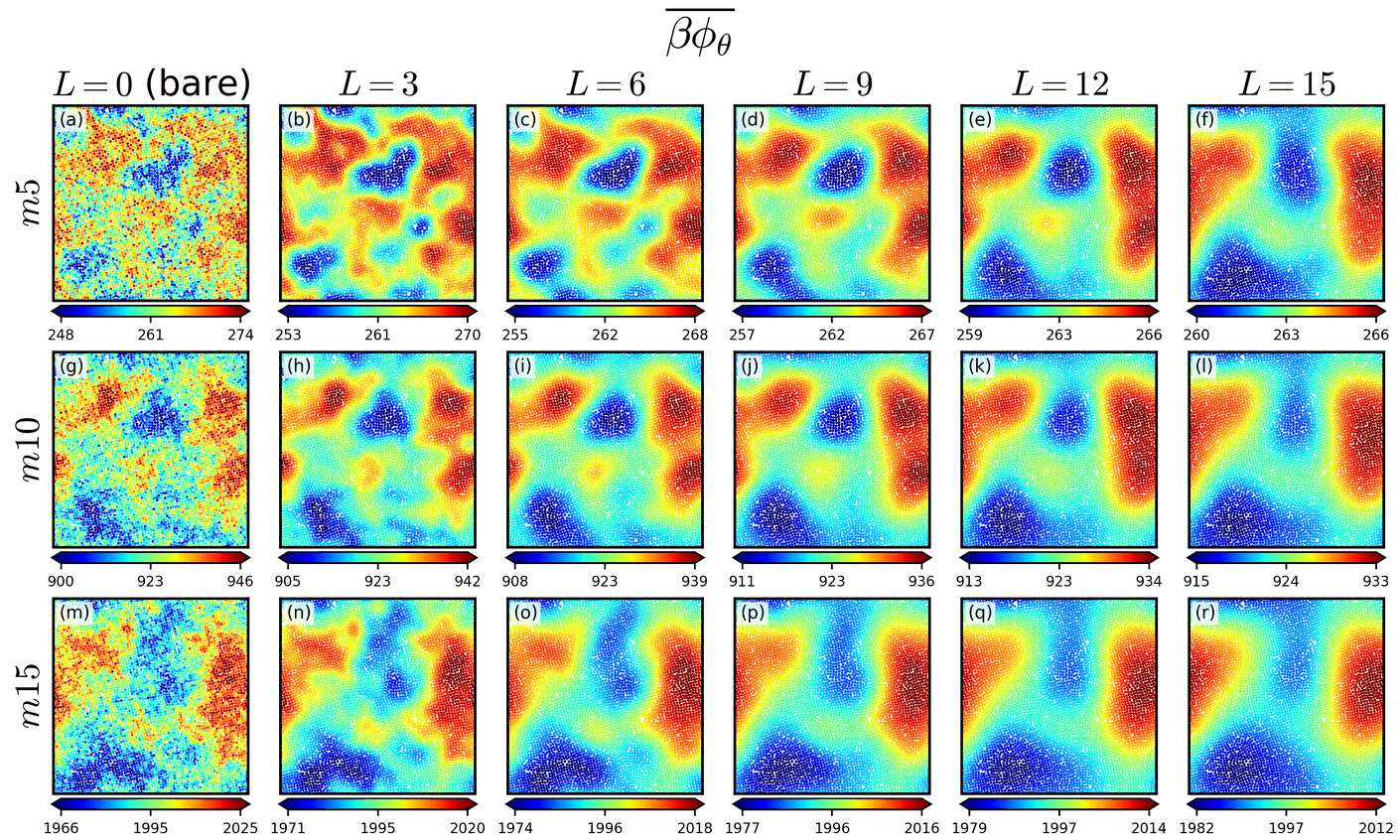}
\caption{50:50 LJ at $T=0.53$: coarse grained anisotropic caging potential $\overline{\beta\phi_\theta}$ computed with cutoffs $r_{\max}=5.08$ (m5), $9.59$ (m10), and $14.12$ (m15), the positions of the fifth, tenth, and fifteenth minimum of $g(r)$ (rows), for $L=0$ (bare) and coarse graining lengths $L=3$, $6$, $9$, $12$, and $15$ (columns).}
\label{fig:mapscganiso}
\end{figure*}

\begin{figure*}[t]
\centering
\includegraphics[width=\textwidth]{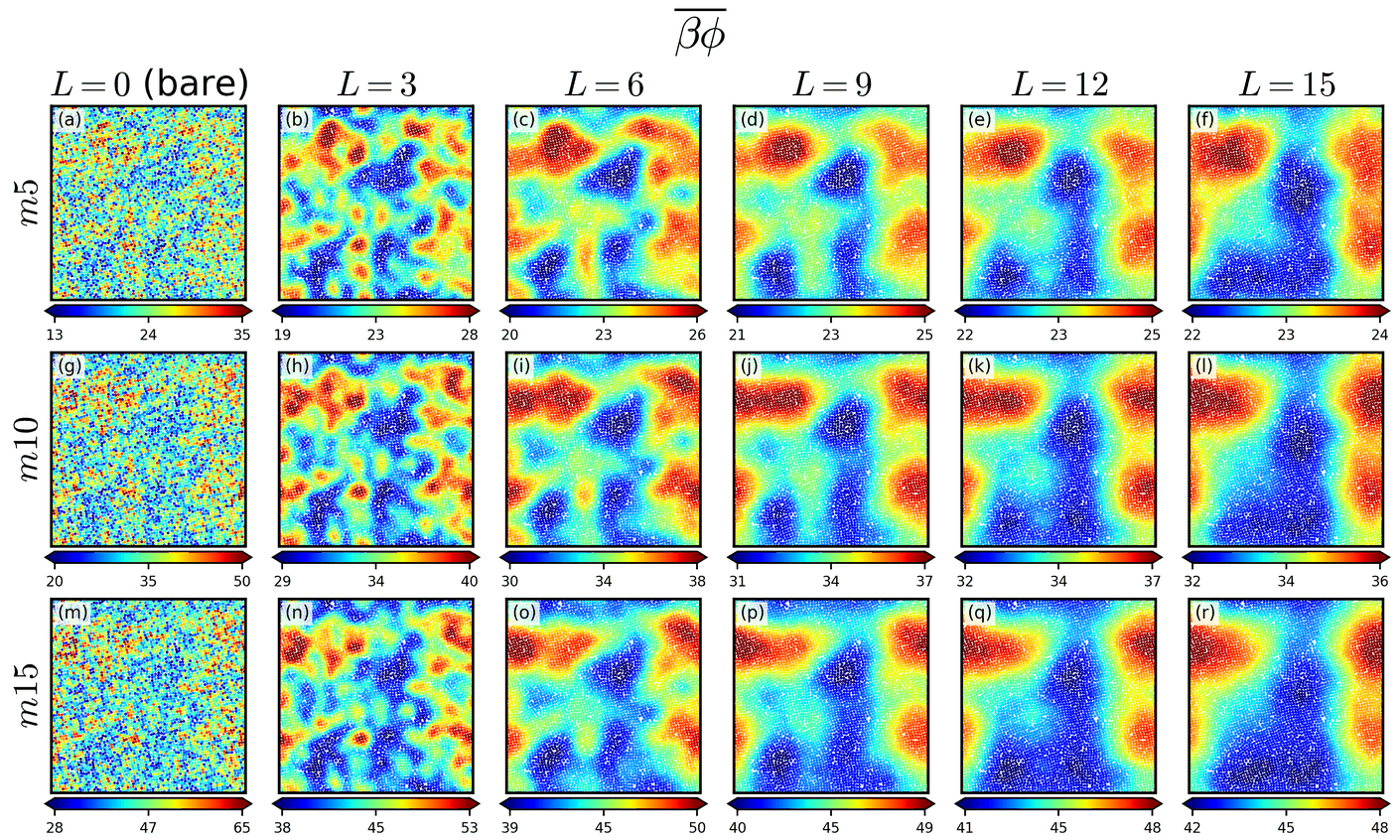}
\caption{Same as Fig.~\ref{fig:mapscganiso}, for the coarse grained isotropic caging potential $\overline{\beta\phi}$ in 50:50 LJ at $T=0.53$.}
\label{fig:mapscgrad}
\end{figure*}

\section{80:20 LJ: a system with hexatic order and ambiguous signs}
\label{app:LJ8020}
We also studied the 80:20 LJ system\cite{tah2018} at $T=1.1$, where $\ta=1047$, with the same methodology as in the main text (36 configurations). This is a well known MRCO forming system and would have been a natural first choice. Surprisingly, however, for most of the structural order parameters the correlation with the dynamics is unphysical, i.e.\ it has the sign opposite to the expected one (Fig.~\ref{fig:LJ8020CR} and Table~\ref{tab:LJ8020}). The isotropic caging potential, $e_{\mathrm{loc}}$, $v_{\mathrm{free}}$, and all four anisotropic order parameters have the opposite sign at all times, while the modified isotropic caging potential has the expected sign but a weak correlation at $t=\ta$. Only the isotropic two body excess entropy $S_2$ and $|\psi_6|$ behave as expected.

\begin{figure}[t]
\centering
\includegraphics[width=\columnwidth]{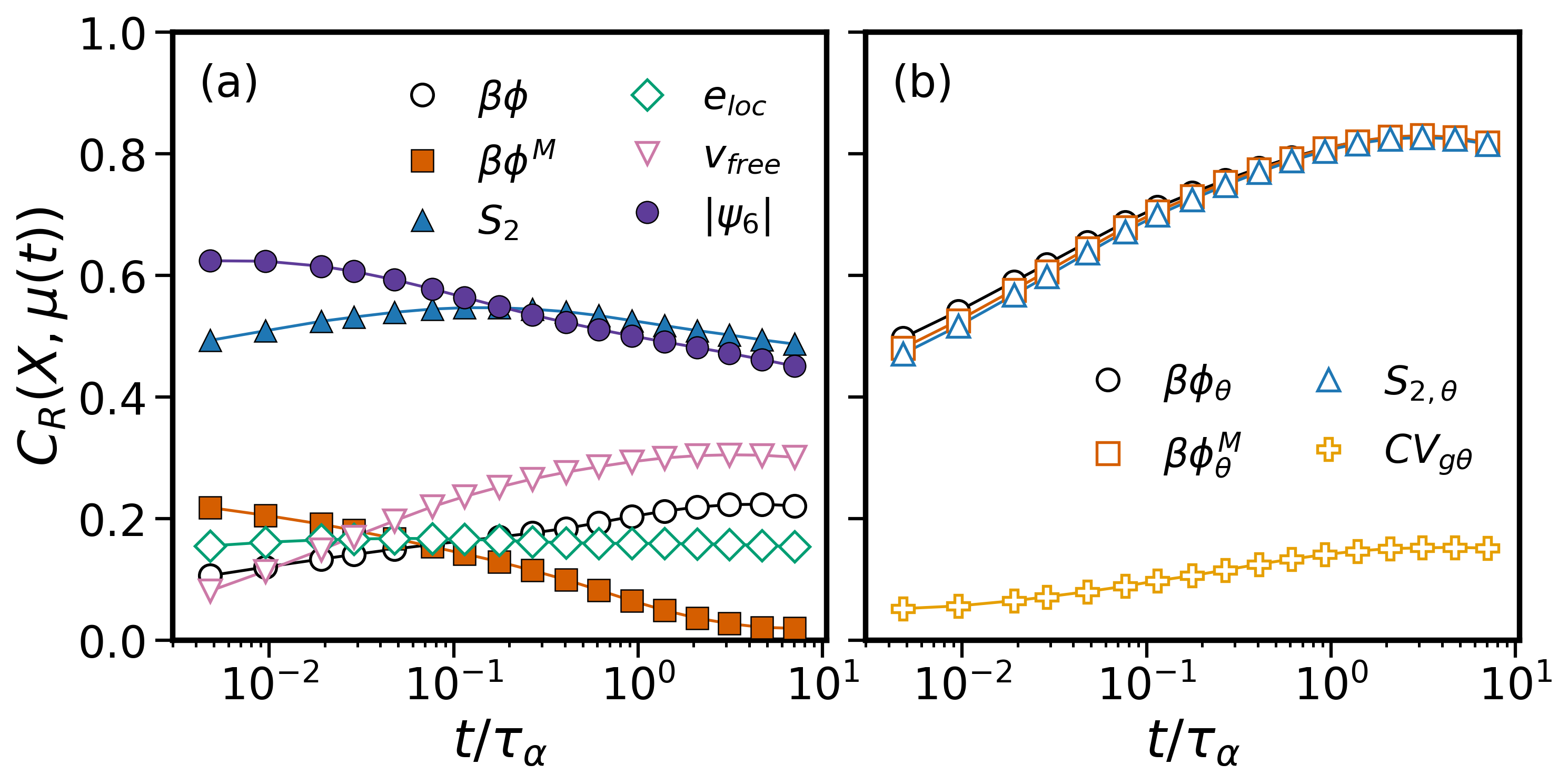}
\caption{Spearman rank correlation $C_R(X,\mu(t))$ between the bare ($L=0$) order parameters $X$ and the mobility $\mu(t)$ as a function of $t/\tau_\alpha$ in the 80:20 LJ system at $T=1.1$: (a) isotropic and (b) anisotropic order parameters. Closed symbols mark points where $C_R$ has the expected sign and open symbols mark points where it has the opposite sign (Sec.~\ref{sec:spear}). Among the isotropic order parameters, $S_2$, $|\psi_6|$, and $\beta\phi^{M}$ have the expected sign, whereas $\beta\phi$, $e_{\mathrm loc}$, and $v_{\mathrm free}$ do not. All anisotropic order parameters have the wrong sign at all times.}
\label{fig:LJ8020CR}
\end{figure}

\begin{table}[b]
\caption{Bare ($L=0$) order parameters of the A particles in the 80:20 LJ system at $T=1.1$. For each order parameter the table lists the sign of $\CR$ expected from physical arguments (Sec.~\ref{sec:spear}), the sign observed, and the magnitude $|\CR|$ at $t=\ta$.}
\label{tab:LJ8020}
\begin{ruledtabular}
\begin{tabular}{lccc}
Order parameter & expected & observed & $|\CR|$ at $t=\ta$\\
\hline
\multicolumn{4}{l}{\textit{Isotropic}}\\
$\beta\phi$ & $-$ & $+$ & 0.21\\
$\beta\phi^{M}$ & $-$ & $-$ & 0.06\\
$S_2$ & $+$ & $+$ & 0.52\\
$e_{\mathrm{loc}}$ & $+$ & $-$ & 0.16\\
$v_{\mathrm{free}}$ & $+$ & $-$ & 0.29\\
$|\psi_6|$ & $-$ & $-$ & 0.50\\
\hline
\multicolumn{4}{l}{\textit{Anisotropic}}\\
$\beta\phi_{\theta}$ & $-$ & $+$ & 0.81\\
$\beta\phi_{\theta}^{M}$ & $-$ & $+$ & 0.81\\
$S_{2,\theta}$ & $+$ & $-$ & 0.81\\
$CV_{g\theta}$ & $+$ & $-$ & 0.14\\
\end{tabular}
\end{ruledtabular}
\end{table}

The reason for this unphysical correlation is evident from the distributions of the order parameters (Fig.~\ref{fig:fisodis}).
We show the distribution for all particles and for the particles with $|\psi_6|>0.95$, which are the slow moving particles. The particles with high hexatic order have a shallower caging potential, a larger free volume and a higher local energy. Only the entropy distribution shows the hexatic particles in a low entropy state, which is why the isotropic $S_2$ has the correct sign; as shown below (Fig.~\ref{fig:LJ8020CR}(a)), this sign flips for the anisotropic entropy (Fig.~\ref{fig:LJ8020CR}(b)).

\begin{figure}[t]
\centering
\includegraphics[width=\columnwidth]{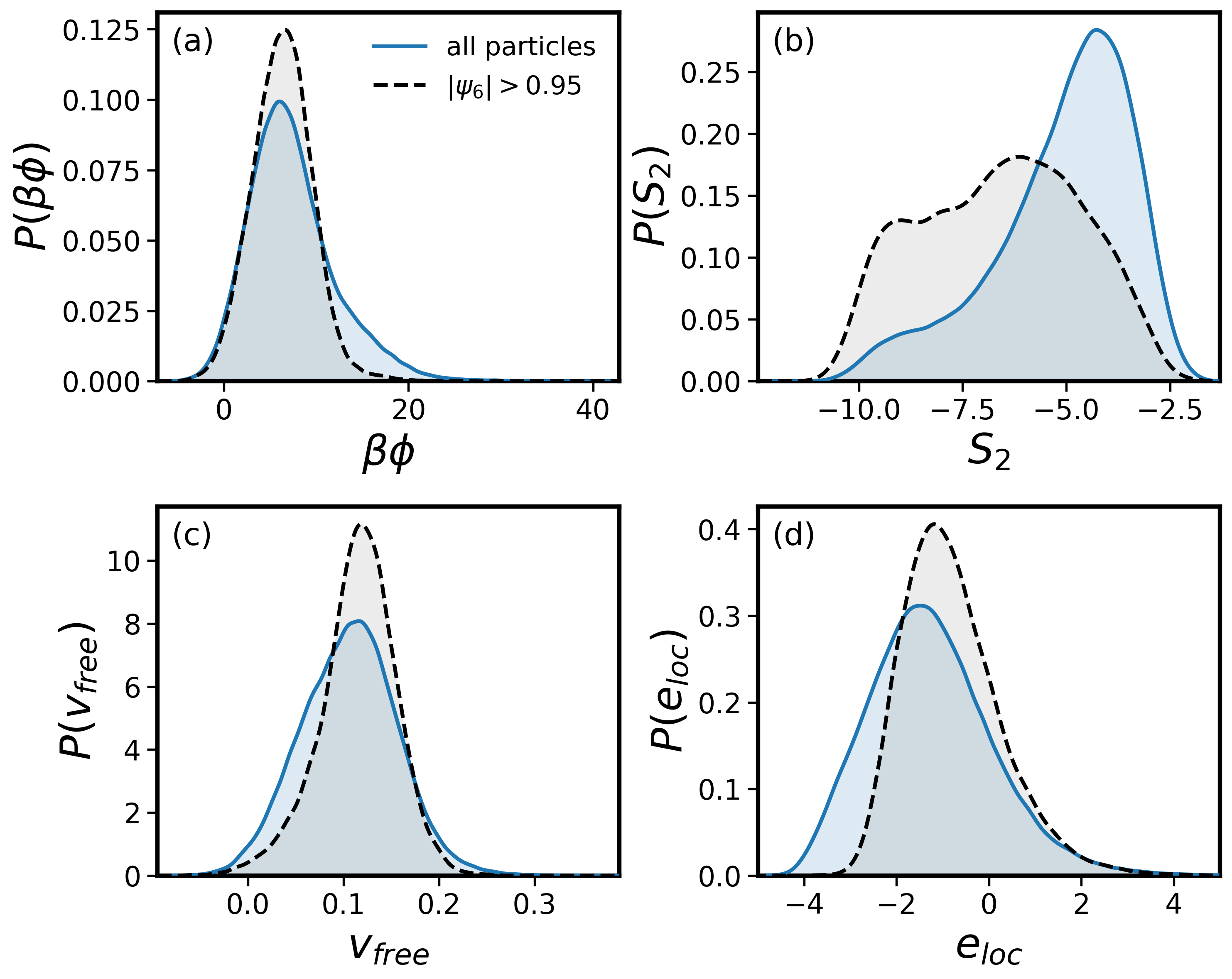}
\caption{Distributions of the different structural order parameters for all $A$ particles (solid line) and those $A$ particles with hexatic order $|\psi_6|>0.95$ (dashed line). (a) isotropic caging potential $\beta\phi$, (b) the isotropic two body excess entropy $S_2$, (c) the Voronoi free volume $v_{\mathrm free}$, (d) the local energy $e_{\mathrm loc}$. The hexatic particles have a shallower caging potential, a larger free volume, and a higher local energy, which is opposite to what is expected for slow particles and explains the unphysical sign of the correlation. Only in entropy can we place them in a low entropy state.}
\label{fig:fisodis}
\end{figure}

In this system it is the $A$ particles that have hexatic order, and these particles have no $B$ neighbours. They are also slow, whereas the non-hexatic $A$ particles with $B$ neighbours are much more mobile. Since $\epsilon_{AB}=1.5$ and $\sigma_{AB}=0.8<\sigma_{AA}$, an $A$ particle with $B$ neighbours has a lower local energy, a smaller Voronoi cell and a deeper caging potential. This gives the unphysical correlation: the slow hexatic particles have the higher energy, larger free volume and shallower cage. The isotropic two body excess entropy is not affected, because a vanishing $g_{AB}$ in the first shell adds a large negative contribution to $S_2$ (Eq.~(\ref{eq:S2})).

\begin{figure}[t]
\centering
\includegraphics[width=\columnwidth]{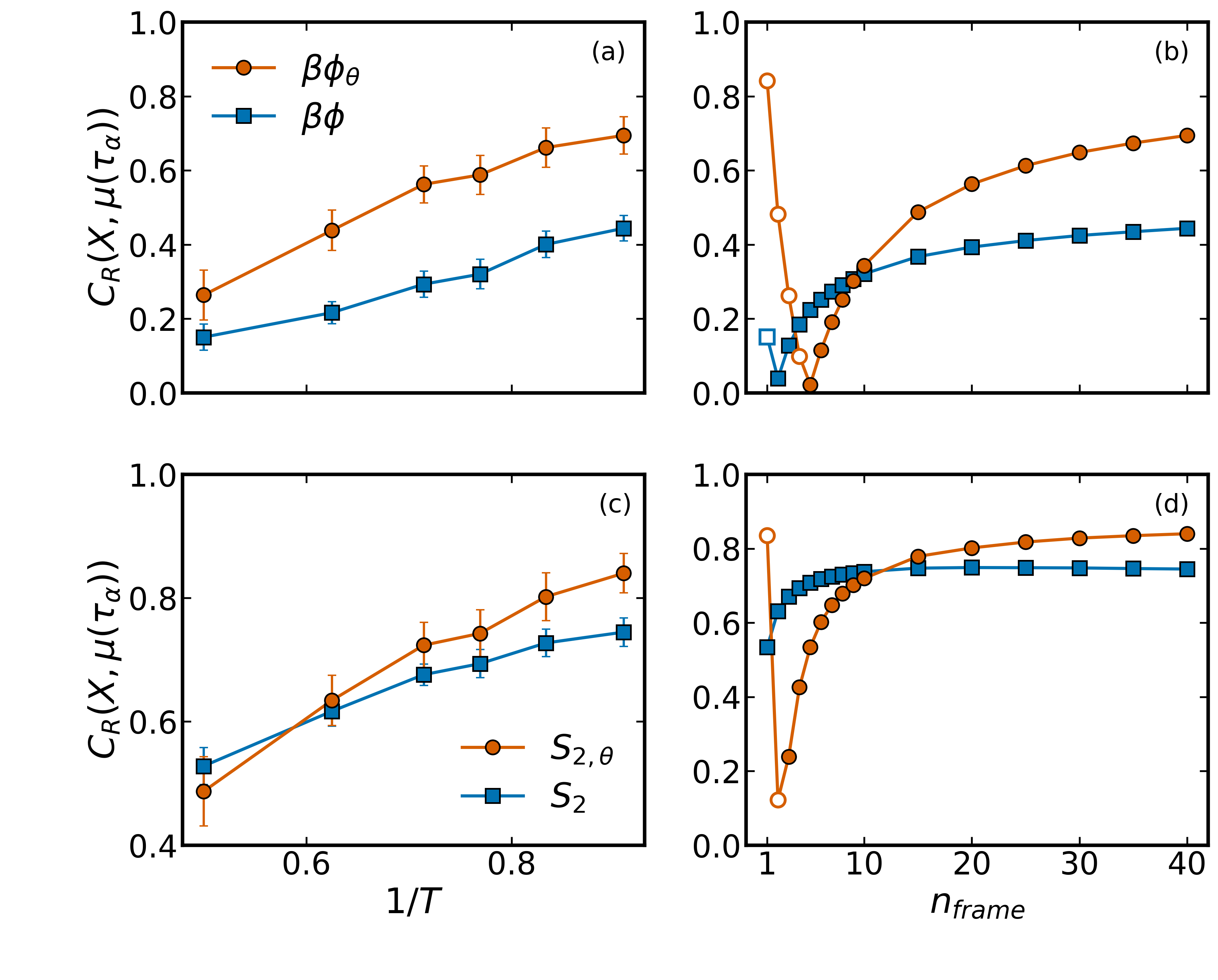}
\caption{ The effect of time averaging: (a) Spearman rank correlation $C_R(X,\mu(\tau_\alpha))$ between the caging potential, (isotropic $\beta \phi$ and anisotropic $\beta\phi_{\theta}$) and the mobility $\mu(t)$ at $t=\tau_\alpha$ for the $A$ particles in the 80:20 LJ system as a function of $1/T$. (b) The same correlation as in (a) but at the lowest temperature studied (T=1.1) as a function of $n_{frame}$ (see text for details). (c) Same as in (a) but for the isotropic and anisotropic two body excess entropy. (d) Same as in (b)  but for the isotropic and anisotropic two body excess entropy.
On cooling, the anisotropic order parameters become more strongly correlated with the dynamics than the isotropic ones. At $n_{\mathrm frame}=1$, the anisotropic correlation is large but of the wrong sign. It changes sign within the first few frames, then increases and saturates, whereas the isotropic correlation changes only weakly with $n_{\mathrm frame}$.}
\label{fig:fchen}
\end{figure}

Next we apply to this hexatic system a recently developed methodology\cite{xia2023}, which has been shown to give a higher correlation between entropy and dynamics when anisotropic contributions are included. Following that methodology, we first average our $g(r,\theta)$, keeping our Gaussian smoothing (Eq.~(\ref{eq:grthetaG})), over 40 time frames, equally spaced in time, that cover the whole $\alpha$ relaxation regime. We then insert this averaged $g(r,\theta)$ into our expressions for the anisotropic order parameters. In Ref.~\onlinecite{xia2023} the anisotropic entropy was correlated with the Debye Waller factor. To remain consistent with the rest of our study, we instead correlate the isotropic and anisotropic entropy and caging potential with the mobility at $\tau_\alpha$, $\mu(\tau_\alpha)$.

\begin{figure*}[t]
\centering
\includegraphics[width=\textwidth]{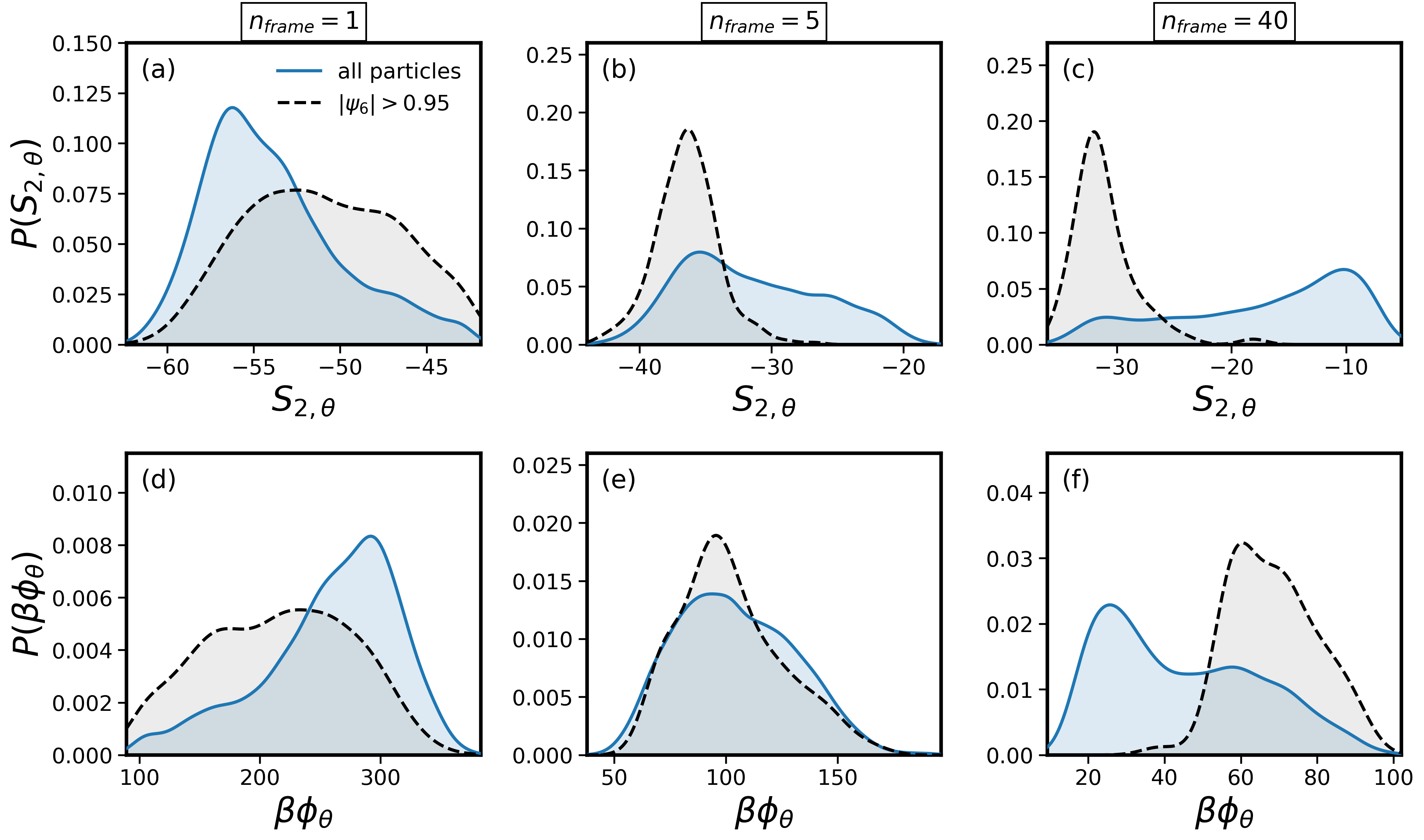}
\caption{Distributions of the anisotropic entropy $S_{2,\theta}$ (top) and the anisotropic caging potential $\beta\phi_\theta$ (bottom) for all $A$ particles (solid) and for $A$ particles with $|\psi_6|>0.95$ (dashed) in the 80:20 LJ system at $T=1.1$, for $n_{\mathrm frame}=1$, $5$, and $40$ (left to right). At $n_{\mathrm frame}=1$, the hexatic particles are in a higher entropy, shallower caging potential than the rest, which gives the unphysical sign of the correlation. As $n_{\mathrm frame}$ increases, they move to lower entropy and a deeper caging potential, and at $n_{\mathrm frame}=40$ the order is reversed.}
\label{fig:fndis}
\end{figure*}

With the frame averaged $g(r,\theta)$ ($n_{\mathrm frame}=40$), the anisotropic caging potential correlates better with the mobility than the isotropic one at all temperatures, and the anisotropic entropy overtakes the isotropic one on cooling, as shown in Figs.~\ref{fig:fchen}(a) and (c), respectively. The advantage of the angle resolved entropy over its radial counterpart is consistent with Ref.~\onlinecite{xia2023}. To understand how this agrees with the wrong signs found above, we compare the two methods. In our method the structural order parameter is calculated at the initial time, whereas in theirs it is calculated by averaging the structure over multiple frames (40), so that the structural evolution during relaxation is incorporated. To isolate the role of this evolution, we plot the correlation of the isotropic and anisotropic entropy and caging potential with the mobility at $\tau_\alpha$ as a function of the number of frames $n_{\mathrm{frame}}$ (Figs.~\ref{fig:fchen}(b) and (d)). 
For each $n_{\mathrm{frame}}$, the structural properties are calculated from the angle resolved pair distribution function averaged over those frames. Because we use Gaussian smoothing, the angle resolved pair distribution function can be computed even for small $n_{\mathrm{frame}}$. The analysis is done at the lowest temperature ($T = 1.1$).

The result at $n_{\mathrm{frame}}=1$, where the structural information comes only from the initial frame, is the same as in our methodology: the correlation of the anisotropic order parameters is high but unphysical (open symbols). As $n_{\mathrm{frame}}$ increases, the correlation moves in the correct direction, with an increasing contribution from the anisotropic parameters. The same evolution is visible in the distributions of the anisotropic caging potential and entropy for all particles and for the hexatic particles at different $n_{\mathrm{frame}}$ (Fig.~\ref{fig:fndis}). At $n_{\mathrm{frame}}=1$ the hexatic particles are in a shallower caging potential and a higher entropy state, which gives the unphysical correlation. At $n_{\mathrm{frame}}=40$, however, the hexatic particles are in a deeper caging potential and a lower entropy state.

\begin{figure*}[t]
\centering
\includegraphics[width=\textwidth]{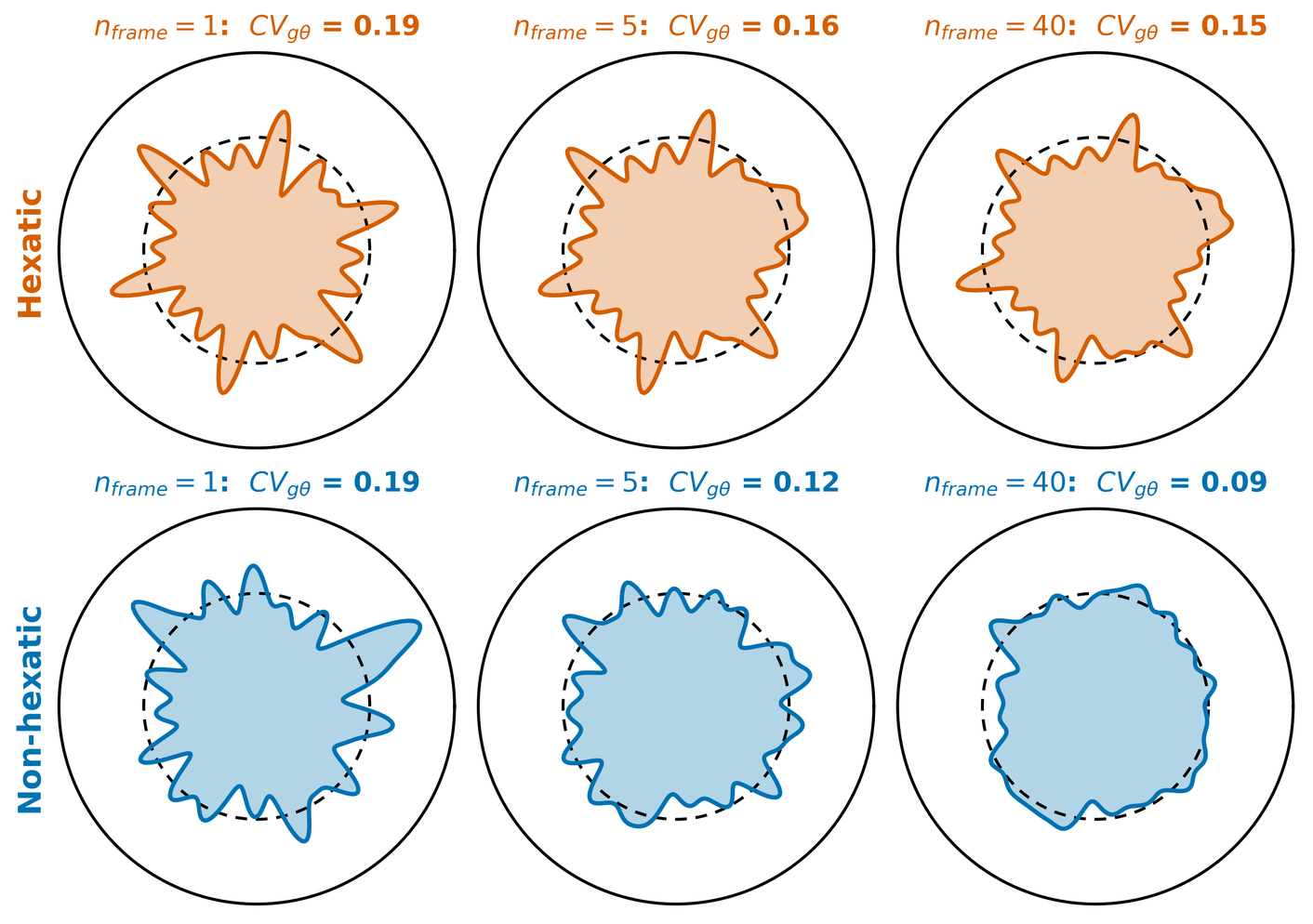}
\caption{Angular distribution function $g^{i}(\theta)$ of a hexatic (top, $|\psi_6|=0.998$) and a non-hexatic (bottom, $|\psi_6|=0.008$) particle in the 80:20 LJ system at $T=1.1$, averaged over the first $n_{\mathrm{frame}}=1$, 5 and 40 snapshots up to $\tau_\alpha$ (left to right). The dashed circle marks $g=1$. $CV_{g\theta}$ is the coefficient of variation of $g^{i}(\theta)$ (Eq.~(\ref{eq:CV})). Frame averaging smooths the non-hexatic $g^i(\theta)$ towards a circle, whereas the hexatic $g^i(\theta)$ changes much less.}
\label{fig:fgtheta}
\end{figure*}

To understand why, we plot $g^{i}({\theta})$ for a hexatic particle and for a non-hexatic one, and mention the corresponding $CV_{g\theta}$ for different $n_{\mathrm{frame}}$ (Fig.~\ref{fig:fgtheta}).
At $n_{\mathrm{frame}}=1$ both particles have similar anisotropy. As $n_{\mathrm{frame}}$ increases, the hexatic particle barely moves, so its neighbours change little, and $g^{i}({\theta})$ and $CV_{g\theta}$ remain almost unchanged. For the non-hexatic particle, which is highly mobile, the positions of the surrounding particles change continuously, which smooths $g^{i}({\theta})$ and lowers $CV_{g\theta}$. A more spiked $g^{i}({\theta})$ gives a lower (more negative) entropy and a deeper caging potential, and a smoothed $g^{i}({\theta})$ gives the opposite. Hence, unless the structural evolution is taken into account, the anisotropic structural order parameters give the wrong correlation in this system. Note that the averaged structure then contains information on the motion of the particles themselves, since mobile particles smoothen their own $g^{i}({\theta})$, so part of the improved correlation is built in by the averaging rather than predicted from the initial structure.

\endgroup

\section*{REFERENCES}

\end{document}